\documentclass[fleqn,usenatbib,useAMS]{aa}

\usepackage{graphicx}   
\usepackage{amsmath}    
\usepackage{amssymb}    
\usepackage[T1]{fontenc}
\usepackage{url,lineno,microtype}
\usepackage{aas_macros}
\usepackage{txfonts}
\usepackage{tikz,xcolor}
\usepackage{hyperref}
\usepackage{subcaption}
\usepackage{physics}
\hypersetup{
        colorlinks = true,
        urlcolor = blue,
        linkcolor = blue,
        citecolor=blue
}
\usepackage[utf8]{inputenc}

\usepackage[english]{babel}          
\usepackage[normalem]{ulem}  
\usepackage{xspace}  
\newcommand{\prodimo}{\textsc{ProDiMo}\xspace}

\author{V. Brunn \inst{1}
\and
Ch. Rab \inst{2,3}
\and
D. Galli \inst{1}
\and
M. Padovani \inst{1}
\and
A. Marcowith \inst{4}}

\institute{
INAF-Osservatorio Astrofisico di Arcetri, Largo E. Fermi 5, 50125 Firenze, Italy\\
\email{valentin.brunn@inaf.it}
\and
Max-Planck-Institut für extraterrestrische Physik, Giessenbachstrasse 1, 85748 Garching, Germany
\and
University Observatory, Faculty of Physics, Ludwig-Maximilians-Universität München, Scheinerstr. 1, 81679 Munich, Germany
\and
Laboratoire Univers et Particules de Montpellier, Université de Montpellier/CNRS, place E. Bataillon, cc072, 34095 Montpellier, France
}
\date{\today}

\title{Energetic particles accelerated via turbulent magnetic reconnection in protoplanetary discs}
\subtitle{II. Feedback on chemistry and observables}
\titlerunning{Energetic particles accelerated in protoplanetary discs. II. Feedback on chemistry and observables}

\date{\today}

\begin{document}

\abstract
{Ionisation regulates the chemistry and magnetic coupling of protoplanetary discs. Energetic particles (EPs) accelerated in situ by turbulence-induced magnetic reconnection may provide an important internal ionisation source in disc atmospheres and intermediate layers.}
{We investigate how locally accelerated EPs affect the thermo-chemical structure and mid-infrared molecular emission of warm inner protoplanetary discs. We also identify any observable diagnostics with the \textit{James Webb} Space Telescope (JWST).}
{We used a grid of thermo-chemical models representative of T Tauri discs, including the EP ionisation source accelerated by turbulent magnetic reconnection.
We analysed the resulting changes in ionisation structure, molecular abundances, synthetic spectra, integrated line fluxes, and line ratios as a function of accretion luminosity, dust settling, and effective EP normalisation, $\kappa'=\gamma\kappa$, where $\kappa$ is the injection efficiency and $\gamma$ rescales the reference accretion-power prescription. We also tested the sensitivity to X-ray luminosity and elemental C/O.}
{Overall, EPs enhance the ionisation rate over a vertically extended layer and produce a stratified chemical response. In UV-irradiated regions, EP-induced secondary photons photodissociate CO and N$_2$, increasing the availability of C- and N-bearing radicals and enhancing HCN and C$_2$H$_2$. Deeper in the disc, where stellar UV photons are attenuated, the electron abundance becomes more directly controlled by EP ionisation, with implications for non-ideal MHD processes. The spectroscopic response is selective and robust: HCN lines are systematically enhanced and provide the strongest single-species tracer, C$_2$H$_2$ shows a weaker but consistent increase, and NH$_3$ lines are depleted. In the fiducial model, the integrated HCN line flux increases by up to $\sim 60\%$, and line ratios involving HCN provide the clearest diagnostics. EP signatures remain detectable with JWST for $\kappa' \gtrsim 0.05$.}
{Locally accelerated EPs can significantly affect the chemistry of warm inner discs and leave a characteristic differential imprint on mid-infrared molecular emission. In particular, HCN and C$_2$H$_2$, interpreted jointly with other molecular tracers and constraints on X-ray irradiation and composition, offer a promising route to constraining this internal ionisation source with JWST. These results motivate the inclusion of EPs in thermo-chemical interpretations of planet-forming discs.}
\maketitle
\section{Introduction}
Protoplanetary discs set the initial chemical and physical conditions in which planets form. The composition of the gas in the inner few astronomical units is of particular importance, as this is the region where terrestrial planets assemble and where the volatile inventory of young atmospheres is accumulated \citep{2010ARA&A..48..205D,2021PhR...893....1O,2023ARA&A..61..287O}. However, interpreting the nature of this region has been limited by the lack of spectroscopic access to warm molecular gas with sufficient sensitivity and spectral resolution, despite earlier detections of molecular emission with \textit{Spitzer} and ground-based facilities \citep{2008Sci...319.1504C,2008ApJ...676L..49S,2010ApJ...720..887P}.

The advent of the \textit{James Webb} Space Telescope (JWST) has transformed this situation. Mid-infrared spectroscopy with MIRI now probes the warm molecular layers of planet-forming discs with unprecedented detail, revealing dense forests of lines from species such as H$_2$O, CO$_2$, HCN, and C$_2$H$_2$ in the inner disc regions \citep{2023FaDi..245..112K,2023FaDi..245...52V,2023A&A...679A.117G,2024A&A...686A.117T}. 
A major outcome of the first JWST surveys is the remarkable chemical diversity of inner discs: some sources are water-rich and others are comparatively CO$_2$-rich, while very low-mass systems can display hydrocarbon-dominated spectra and evidence for gas-phase C/O ratios above unity \citep{2023NatAs...7..805T,2024A&A...689A.231K,2024Sci...384.1086A,2025A&A...702A.126G}. 
These observations provide a new empirical benchmark for thermo-chemical models and, at the same time, they expose important gaps in our understanding of the processes that regulate the chemistry of the warm inner disc \citep{2023ARA&A..61..287O, woitke2024}.

Several mechanisms have been proposed to explain the diversity revealed by the JWST, including high-temperature gas-phase chemistry, grain growth and settling, radial drift of icy pebbles, dust traps, and the presence of cavities or substructures \citep{2004A&A...421.1075D,2012A&A...539A.148B,2012A&A...538A.114P,2018A&A...618A.182B,2021ApJ...921...84K,2023FaDi..245..112K,2023FaDi..245...52V}. 
Yet no single framework appears able to account for the full observed diversity in molecular inventories and line ratios across systems. 
Part of the difficulty is that mid-infrared spectra probe only a limited vertical range because of continuum optical depth, while the emitting molecules are not necessarily co-spatial and can trace distinct temperatures, densities, and irradiation conditions \citep{2009A&A...501..383W,2023FaDi..245...52V,2024A&A...686A.117T}. 
As a result, the interpretation of JWST spectra is highly sensitive to the vertical thermal and chemical stratification of the disc, as well as to the still uncertain balance between transport, irradiation, and local energy dissipation \citep{2004ApJ...615..972G,2009A&A...501..383W,2014prpl.conf..317D,2023ARA&A..61..287O}.

Ionisation is one of the key parameters controlling this stratification. 
It affects the abundance of radicals and molecular ions, modifies the thermal balance through non-thermal heating, and regulates the coupling between the gas and magnetic fields \citep{2004ApJ...615..972G,2012ApJ...756..157G,2013MNRAS.436.3446E,2014ApJ...794..123C}. 
Standard disc models usually consider ionisation by stellar UV and X-rays, Galactic cosmic rays (GCRs), and radionuclides \citep{2004ApJ...615..972G,2012ApJ...756..157G,2014ApJ...794..123C,2017MNRAS.472.2447G}. 
UV photons are efficiently absorbed by dust, and hence cannot penetrate deeper layers, X-rays are attenuated with depth even when scattering is included, and the flux of GCRs can be substantially reduced by stellar winds and magnetic shielding \citep{2013MNRAS.436.3446E,2013ApJ...772....5C,2014ApJ...794..123C,2015A&A...582L..13P,2018A&A...614A.111P}. 
This raises the possibility that additional, currently under-explored ionisation channels contribute to setting the chemistry of the observable warm molecular layers.

A particularly promising candidate is ionisation by energetic particles (EPs) accelerated in situ within the disc environment \citep{2016A&A...590A...8P,2017A&A...603A..96R,2017MNRAS.472...26R,2019ApJ...883..121O,2023MNRAS.519.5673B}. 
Magnetic reconnection is expected wherever strong field gradients and current sheets develop in magnetised accretion flows, while both analytical arguments and numerical experiments have shown that turbulent reconnection can efficiently accelerate particles through a first-order Fermi-like process \citep{2012PhyS...86a8401D,2012PhRvL.108x1102K,2020PhPl...27a2305L,2023JHEAp..40....1Z}. 
Turbulent reconnection has also been proposed as a source of locally accelerated low-energy cosmic rays in molecular clouds by \citet{Gaches2021CRAFT}, providing a related application of first-order Fermi acceleration outside discs.
In the context of young stellar systems, stellar EPs associated with flares have already been shown to alter disc ionisation and chemistry, especially in the upper layers \citep{2017A&A...603A..96R,2024MNRAS.530.3669B}. 
More recently, disc-internal turbulent magnetic reconnection has emerged as a physically motivated source of locally accelerated particles capable of producing substantial ionisation in disc atmospheres and intermediate layers (\citealt{2026A&A...706A.233B}, Paper I hereafter). 
Unlike externally incident radiation fields or CR sources, such a source is generated within the disc itself; therefore, it is less directly affected by wind modulation or by attenuation before reaching the disc surface \citep{2013ApJ...772....5C,2014ApJ...794..123C,2026A&A...706A.233B}.

This possibility is particularly relevant in the JWST era. 
Many of the molecules now routinely observed in the mid-infrared, such as H$_2$O, OH, HCN, C$_2$H$_2$, and CO$_2$, are sensitive to the local ionisation environment either directly through ion-neutral chemistry or indirectly through changes in temperature, radical abundances, and molecular dissociation pathways \citep{2004ApJ...615..972G,2009ApJ...701..142G,2023ARA&A..61..287O}. 
A local source of EPs may therefore modify both the chemical structure of the emitting layers and the synthetic spectra used to interpret the data, as illustrated by recent observational and modelling studies \citep{2023FaDi..245...52V,2023NatAs...7..805T,2024Sci...384.1086A,2024ApJ...972...88L,2026A&A...706A.233B}.

The paper is organised as follows. In Sect.~2, we present the disc models and the implementation of the EP ionisation prescription. In Sect.~3, we analyse the impact of EPs on the ionisation structure and molecular abundances, we investigate the resulting infrared molecular spectra and identify potential observational diagnostics. In Sect.~4, we discuss the implications and limitations of our results. Finally, Sect.~5 summarises our conclusions.

\section{Method}
In this section, we present the modelling framework used to investigate the thermo-chemical and spectroscopic impact of ionisation by locally accelerated EPs in protoplanetary discs.
\subsection{Reference \textsc{ProDiMo} model}
\label{sec:method_reference_model}
Our reference disc model was computed with the thermo-chemical code \textsc{ProDiMo} \citep{2009A&A...501..383W,kamp2010,thi2011b}, using a parametric density structure, continuum radiative transfer, gas heating and cooling balance, and steady-state chemistry. The adopted set-up follows the fiducial T~Tauri configuration explained in detail in \citet{woitke2016}, with only a few modifications tailored to the present study. This reference model provides the background physical and chemical structure onto which the EP ionisation source is added, as described in Sect. \ref{sec:epionisation}.

The central star was assumed to have a mass of $M_\star = 0.7\,M_\odot$, a luminosity of $L_\star = 1.0\,L_\odot$, and an effective temperature of $T_{\rm eff}=4000$ K, representative of a classical T~Tauri star. The stellar UV field was tied to the accretion luminosity by adding an accretion-generated UV component with $L_{\rm acc}=0.1\,L_\odot$. This component was represented as a $T=10\,000\,\mathrm{K}$ blackbody spectrum, which provided the excess UV radiation associated with accretion shock onto the young star. High-energy irradiation was described by an X-ray luminosity $L_{\rm X}=2\times10^{30}$ erg s$^{-1}$, with a bremsstrahlung spectrum of temperature $T_{\rm X}=2\times10^{7}$ K. The cosmic-ray ionisation was described using the solar-maximum parametrisation of \citet{2013ApJ...772....5C}, corresponding to $\zeta_{\rm GCR}\approx 10^{-19}\,\mathrm{s^{-1}}$. The dust population extended from a minimum grain size $a_{\rm min}=0.05\,\mu\mathrm{m}$ to a maximum size of $a_{\rm max}=1000\,\mu\mathrm{m}$, following a power-law size distribution $f(a)\propto a^{-3.5}$. The global dust-to-gas mass ratio was set to 0.01. Dust settling was computed with the prescription of \citet{2019A&A...625A.108R}, adopting a turbulent mixing parameter $\alpha_{\rm set}=10^{-3}$ (see also \citealt{woitke2024} for details of the implementation in \textsc{ProDiMo}). Polycyclic aromatic hydrocarbons were included with an abundance of 1\% of the interstellar value. Although the PAH opacities were not explicitly included in the radiative transfer, their contributions to photoelectric heating and to charge-carrier chemistry were taken into account. The chemistry was based on the UMIST 2012 \citep{mcelroy2013} network and included gas-phase reactions, adsorption and desorption processes, and photoreaction rates computed consistently from the local UV radiation field, as well as X-ray chemistry. In total, we included 235 chemical species and 3054 chemical reactions; for further details on the network, we refer to \citet{kamp2017}. The model was computed on a 2D grid with $N_R=100$ radial points and $N_Z=100$ vertical points. This set-up allowed us to capture the main thermal and chemical transitions across the disc atmosphere and mid-plane, providing the background structure used throughout this work.

The adopted gas-phase elemental abundances are listed in Table~\ref{tab:elements} \citep{kamp2017}. The fiducial C/O ratio is 0.457. In addition to the stellar and accretion components, the model includes an isotropic external ultraviolet field with $\chi_{\rm ISM} = 1$, where $\chi_{\rm ISM} = 1$ scales the field strength relative to the standard interstellar radiation field of \citet{Draine1978}. The bolometric accretion luminosity is not itself the luminosity integrated over the FUV band; the adopted 10\,000 K spectrum sets the fraction emitted there.

\begin{table}
\caption{Adopted elemental and PAH abundances in the fiducial model \citep{kamp2017}.}
\label{tab:elements}
\centering
\begin{tabular}{lr}
\hline\hline
Species & $12+\log_{10}(n_i/n_{\langle\mathrm{H}\rangle})$\\
\hline
H   & 12.00 \\
He  & 10.98 \\
C   & 8.14 \\
N   & 7.90 \\
O   & 8.48 \\
Ne  & 7.95 \\
Na  & 3.36 \\
Mg  & 4.03 \\
Si  & 4.24 \\
S   & 5.27 \\
Ar  & 6.08 \\
Fe  & 3.24 \\
PAH & 3.44 \\
\hline
\end{tabular}
\end{table}
The stellar X-ray spectrum is normalised by $L_X$, while its shape is set by $T_X$. Its local intensity is calculated with geometrical dilution and attenuation by the radial columns; energy-dependent cross sections determine the primary photoionisation rates, and the deposited energy drives secondary ionisations with yields that depend on the local electron and H/H$_2$ fractions. The optional X-ray scattering radiative-transfer mode is disabled in these models.

Varying the turbulent dust-mixing parameter mainly affects the vertical distribution of dust grains and, consequently, the penetration of stellar UV photons. In the reference settling prescription, increasing $\alpha_{\rm set}$ from $10^{-4}$ to $10^{-3}$ lifts more small grains in the disc atmosphere, increasing the local opacity and shifting the UV photosphere upward. This reduces the UV field by several orders of magnitude in the intermediate layers, while the response of the electron abundance remains more localised to the UV-regulated surface; deeper in the disc, where UV photons are already attenuated, the electron density, $n_{\rm e}$, is much less sensitive to dust mixing. These trends, shown in Appendix~\ref{app:alpha_effect}, illustrate that turbulent mixing modifies the radiative and ionisation structure of the atmosphere while leaving the deeper non-UV-regulated layers comparatively less affected.

To connect the thermo-chemical structure to observable quantities, we computed synthetic spectra from the \prodimo models. The spectral energy distribution was sampled over 300 wavelength points between 0.0912 $\mu$m and $10^4$ $\mu$m. In addition, line fluxes were calculated for the molecular and atomic species of interest, allowing for direct comparison between models with and without EP ionisation. To construct the spectra, we used the fluxes from the escape probability treatment applied for the heating and cooling balance \citep{2009A&A...501..383W}. These fluxes are, in most cases, in good agreement with detailed line radiative-transfer methods \citep{woitke2018} and are well suited for our purposes, as our aim here is only to make a comparison between the different models.

In the present study, we focus on mid-infrared molecular diagnostics accessible to JWST/MIRI in the $10$-$25\,\mu$m range. From the synthetic spectra, we extracted both individual line fluxes and species-integrated line fluxes, which were then used to quantify the spectroscopic impact of EP ionisation through flux variations and line-ratio diagnostics. Thus, this observational post-processing provides the link between the modified disc chemistry and the signatures that may be accessible in current infrared observations.

\subsection{EP ionisation}
\label{sec:epionisation}
The modelling for the EP ionisation produced by turbulence-induced magnetic reconnection is the acceleration and transport treatment developed in Paper~I. This framework is used to derive the ionisation rates discussed in Sect.~\ref{sec:results}, and displayed on the top-left panel of Fig. \ref{fig:chem_ratio}. In that approach, the local disc thermochemical structure was first used to identify regions where turbulence-induced magnetic reconnection can efficiently accelerate particles. At each grid cell, the gas's turbulent and magnetic properties determine the reconnection geometry, the acceleration rate, the escape time, and the injection time. These quantities were then used to construct a local non-thermal particle distribution based on a Fermi-like acceleration model acting on the high-energy tail of the thermal population. More specifically, the injected spectrum was obtained from the stationary solution of the acceleration equation, evaluated at the characteristic current-sheet lifetime. The resulting supra-thermal tail of the energy distribution is characterized by a power law of index $p=2.5$, with a low-energy injection threshold and a maximum energy determined by the minimum of the finite-time acceleration limit and the confinement limit. Its normalisation was fixed by assuming that a fraction, $\kappa$, of the local viscous accretion power is channelled into non-thermal particles. Once the local injection spectrum has been computed, protons, primary and secondary electrons are propagated through the disc material using the continuous slowing-down approximation \citep{1973PASJ...25..327T,Padovani2009}. At each traversed column density, the propagated particle distributions were used to compute the primary and secondary ionisation rates. The contribution from all reconnection-active layers was then vertically combined through a thickness-weighted average, yielding the final 2D map $\zeta_{\rm EP}(R,z)$. This is the method adopted throughout the present paper. Appendix \ref{app:semianalytic} introduces a simplified semi-analytic formulation, to facilitate future implementation in thermo-chemical disc models. The latter is not used in the present study, but is presented as a practical alternative for community reuse, to estimate the ionisation rate produced by EP accelerated by turbulence-induced magnetic reconnection.

\subsection{Viscous accretion energy dissipation and consistency with observations}

In the framework adopted in \citet{2024MNRAS.530.3669B} and Paper~I, the rate of viscous energy dissipation and, hence, the energy reservoir available for non-thermal particle acceleration, is tied to the local viscous accretion rate. It is therefore useful to compare the accretion rates implied by the viscous disc structure with those inferred from standard observational estimates. Within the viscous disc formalism, the accretion rate is given by
\begin{equation}
    \dot{M}_{\rm acc} = 3\pi \nu \Sigma_{\rm act},
\end{equation}
where $\nu = \alpha c_{\rm s} H$.
Here, $\alpha$ is the dimensionless viscosity parameter, $c_{\rm s}$ the local sound speed, and $H$ the pressure scale height.
The quantity $\Sigma_{\rm act}$ denotes the surface density of the layer active to the magnetorotational instability (MRI), rather than the total disc surface density. In this approach, $\dot{M}_{\rm acc}$ follows self-consistently from the local thermodynamic and ionisation structure of the disc, through the adopted prescription for $\alpha$ and the extent of the MRI-active layer \citep{2019A&A...632A..44T}. An independent estimate can be obtained from the accretion luminosity through the usual free-fall relation, $L_{\rm acc} \simeq G M_* \dot{M}_{\rm acc}/R_*$ \citep{1998ApJ...495..385H}, where $M_*$ and $R_*$ are the protostellar mass and radius, respectively.
The latter relation can be written in practical units as
\begin{equation}
    L_{\rm acc} \approx 0.1
\left(
\frac{\dot{M}_{\rm acc}}{10^{-8}\,M_\odot\,{\rm yr^{-1}}}
\right)
L_\odot.
\end{equation}
This relation is commonly used to infer accretion rates from observations and implicitly assumes magnetospheric free-fall accretion. For all \prodimo models studied in Appendix~\ref{app:chem_variation_EP}, the viscous prescription yields accretion rates that are systematically lower, by roughly one to two orders of magnitude, than those implied by the observational luminosity-based calibration. For example, for $L_{\rm acc}=0.1\,L_\odot$, the observational relation corresponds to $\dot{M}_{\rm acc}\sim10^{-8}\,M_\odot\,{\rm yr^{-1}}$ \citep{1998ApJ...492..323G}, whereas the viscous prescription gives a value between $\sim10^{-10}-10^{-9}\,M_\odot\,{\rm yr^{-1}}$ depending on the dust mixing properties. As a consequence, the accretion heating rate entering the non-thermal particle prescription of Paper~I ($\Gamma_{\rm B26}$) is likely underestimated with respect to what would be expected for discs with observationally inferred accretion rates of the order of $10^{-8}\,M_\odot\,{\rm yr^{-1}}$. In Paper~I, the non-thermal energy injection rate is written as
\begin{equation}
\dot{U}_{\rm nt} = \kappa \,\Gamma,
\end{equation}
where $\Gamma$ is the local viscous dissipation rate. If the latter is underestimated by a factor $\gamma$ relative to the effective accretion power implied by observations, we can write
\begin{equation}
\Gamma' = \gamma\,\Gamma_{\rm B26}
\end{equation}
and, therefore, we have
\begin{equation}
\dot{U}'_{\rm nt} = \kappa\,\Gamma'
= \kappa\,\gamma\,\Gamma_{\rm B26}
\equiv \kappa'\,\Gamma_{\rm B26},\quad\text{with}\quad \kappa' = \kappa\,\gamma.
\end{equation}

To account for the difference between the reference viscous prescription of Paper I and the accretion power adopted here, we introduce the effective normalisation $\kappa’=\gamma\kappa$, with $\gamma\sim10$–$100$. Here, $\kappa$ remains the physical fraction of the available power injected into non-thermal particles, while $\kappa’$ sets the EP power used in our models relative to the reference normalisation of Paper I. Consequently, if in Paper I both $\kappa$ and $\kappa'$ are identical, in the present work, the fiducial $\kappa’=1$ corresponds to a physical injection efficiency of $0.01$–$0.1$ for the adopted range of $\gamma$, not to unit efficiency. The conversion between $\kappa’$ and $\kappa$ depends on the uncertain dissipation prescription and should not be interpreted as an independent constraint on the acceleration efficiency.

\section{Results: Disc response to EP ionisation}\label{sec:results}

In this section, we present the thermo-chemical and spectroscopic response of the disc to ionisation by locally accelerated EPs, first for the fiducial model and then across the explored parameter space.

\subsection{Fiducial model: physical and observational impact of EP ionisation}\label{sec:resultfiducialmodel}

We first examined a fiducial disc model, defined by an accretion luminosity, $L_{\rm acc}=0.1\,L_\odot$, and a dust mixing parameter, $\alpha_{\rm set}=10^{-3}$, to characterise in detail how EP ionisation modifies both the disc structure and its observable molecular signatures.
\subsubsection{Impact on chemistry}\label{sec:chemresponse}

\begin{figure*}
\centering
 
  \includegraphics[width=\linewidth]{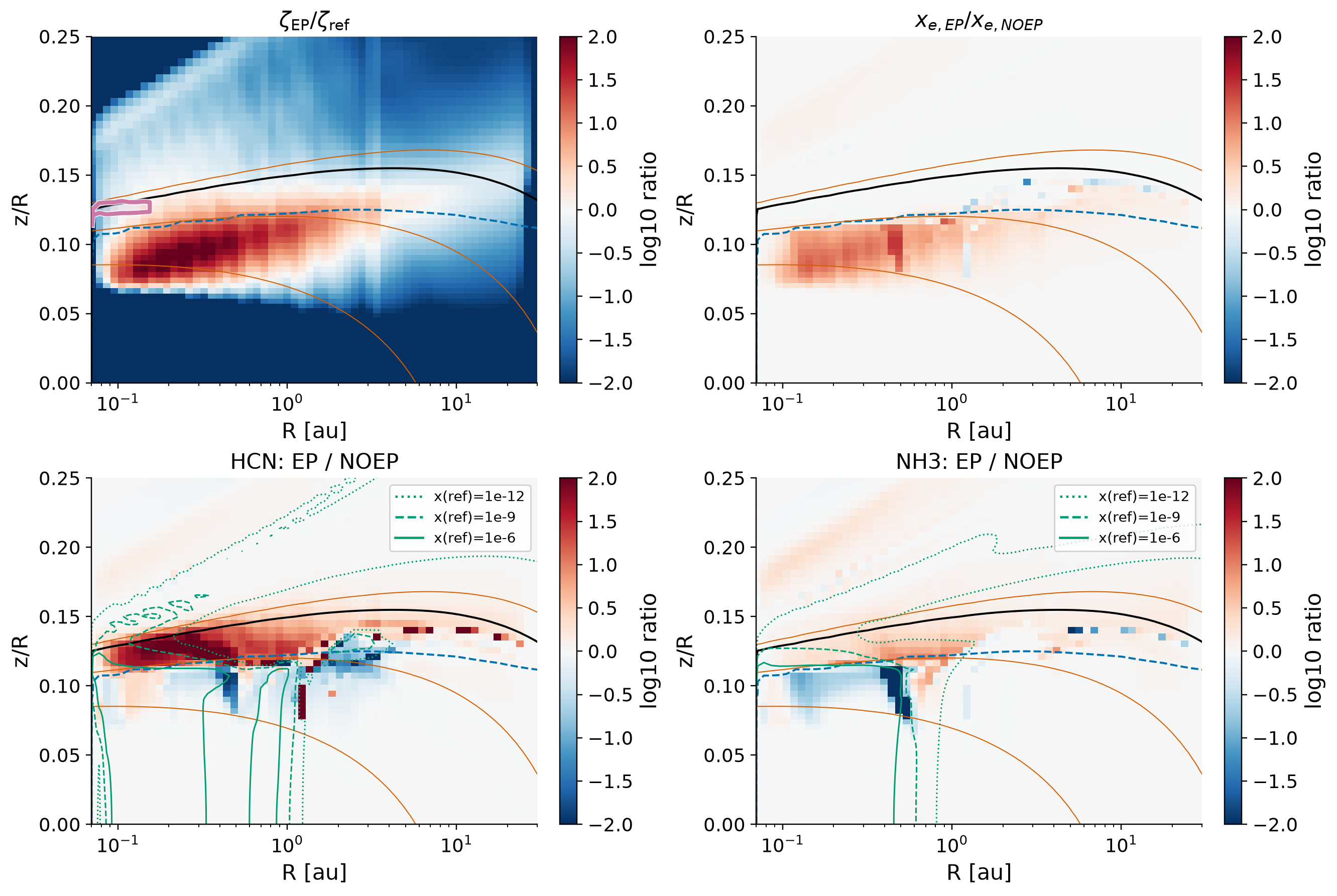}
\caption{2D maps showing the effect of EP ionisation on the disc thermo-chemical structure.
\textit{Top-left} : Ratio of the EP ionisation rate $\zeta_{\rm EP}$ to the reference ionisation rate, $\zeta_{\rm ref}$.
The pink contour delimits the HCN emitting region in the EP model, obtained by summing the contributions of all HCN transitions between 10 and 25~$\mu$m.
\textit{Top-right} : Corresponding ratio of the electron abundance, $x_{\rm e}^{\rm EP}/x_{\rm e}^{\rm ref}$.
\textit{Bottom} : HCN (left) and NH$_3$ (right) abundance ratios, with reference absolute abundance contours at $10^{-12}$, $10^{-9}$ and $10^{-6}$ per H nucleus (green dotted, dashed, and solid ). The blue dashed line marks the $\chi=1$ (Draine UV field), the black line the $A_{\rm V}=1$ mag surface, and the orange contours indicate vertical hydrogen column densities from top to bottom: $5\times10^{22}$, $5\times10^{23}$ , and $5\times10^{24}\,\mathrm{cm^{-2}}$.
}
\label{fig:chem_ratio}
\end{figure*}

\begin{figure*}
\centering
 
  \includegraphics[width=0.9\linewidth]{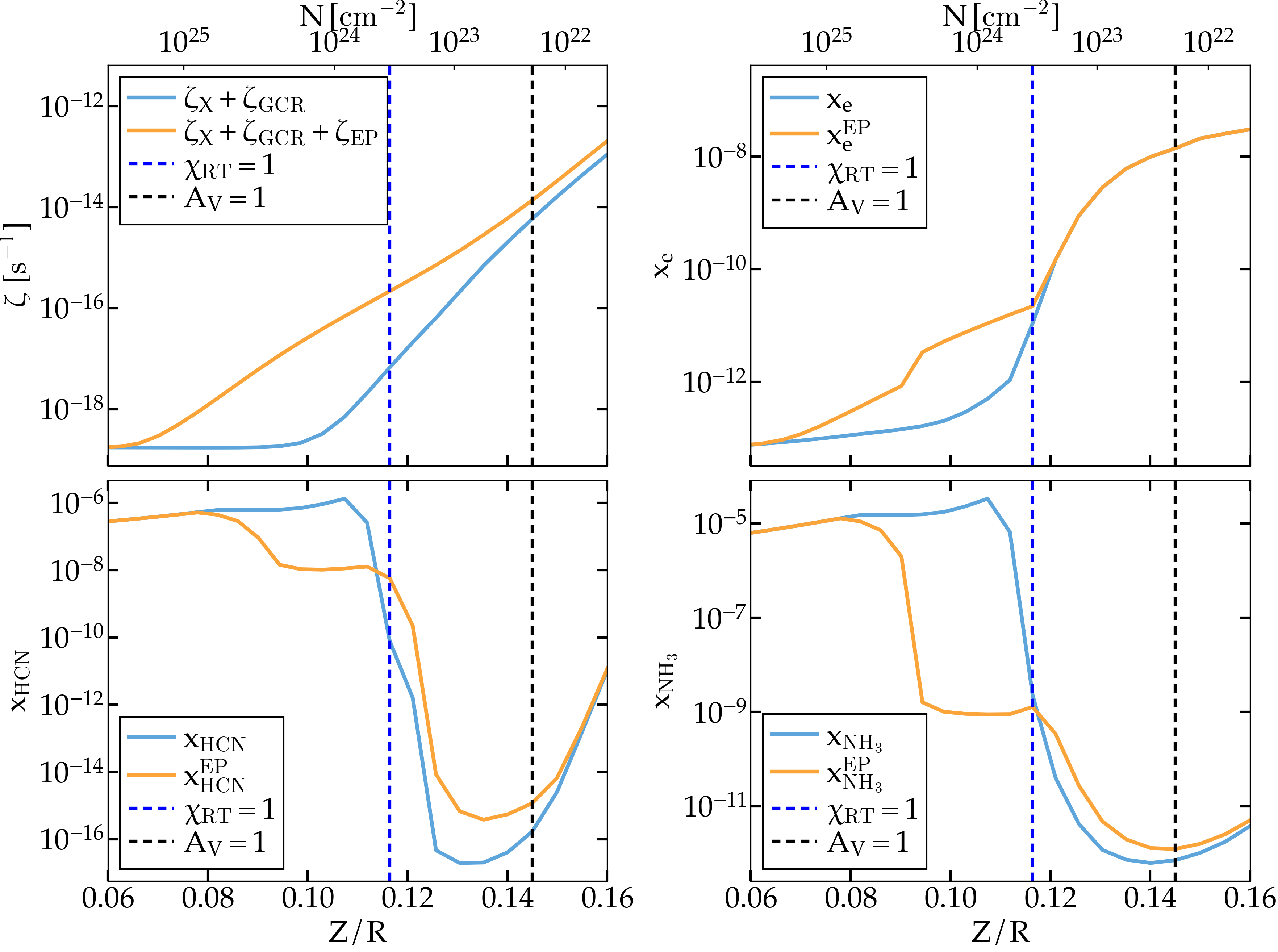}
 \caption{Vertical cuts at $R\simeq0.4$ au showing the effect of EP ionisation on the local ionisation and chemistry as a function of $Z/R$; orange curves correspond to the model including EPs, and blue curves to the reference model without EPs. {\it Top-left}: Reference ionisation rate, $\zeta_{\rm ref}$ and total ionisation rate $\zeta_{\rm EP}+\zeta_{\rm ref}$. {\it Top-right}: Corresponding electron abundance, $x_{\rm e}$. {\it Bottom panels}: Abundances of HCN (left) and NH$_3$ (right). The blue dashed line marks the $\chi=1$ surface and the black dashed line the $A_{\rm V}=1$ surface; the upper axis gives the corresponding vertical hydrogen column density.}
\label{fig:chem_vertical}
\end{figure*}

The chemical response to EP ionisation is shown in Figs.~\ref{fig:chem_ratio} and~\ref{fig:chem_vertical}, which provide complementary 2D maps and vertical cuts through the disc. Taken together, these figures show that the EP imprint is vertically extended but chemically stratified. The ionisation rate is modified over a broad layer, whereas electron and molecular abundances respond only in selected sub-regions, depending on the local UV field, charge balance, and dominant reaction pathways.

The top-left panel of Fig.~\ref{fig:chem_ratio} shows the ratio $\zeta_{\rm EP}/\zeta_{\rm ref}$, where $\zeta_{\rm ref}=\zeta_{\rm X}+\zeta_{\rm GCR}$ is the sum of the X-ray and GCR ionisation rates in the reference model. The quantities labelled $\zeta$ are the sum of ionisations of H, H$_2$, and He per H nucleus. In the region of the inner $\sim 10$ au, EPs enhance the ionisation rate over a broad layer extending from $Z/R\simeq0.16$ to $0.06$, corresponding to vertical column densities of about $N_{\rm H}\simeq5\times10^{22}$--$5\times10^{24}\,\mathrm{cm^{-2}}$. This is the region where the EP ionisation rate becomes comparable to, or exceeds, that of high-energy H$_2$ ionisation sources. For a detailed discussion of the geometry of the EP ionisation, we refer to Paper~I. The important point here is that EPs modify the ionisation structure over a wide range of column densities, so that their chemical and physical imprint is not restricted to a single vertical layer .

The electron response, shown in the top-right panel of Fig.~\ref{fig:chem_ratio}, is more localised. Although $\zeta$ is enhanced up to $Z/R\simeq0.16$, the increase in the electron abundance $x_{\rm e}=n_{\rm e}/n_{\langle\mathrm{H}\rangle}$ is mostly confined to the lower part of the EP-affected layer, approximately $Z/R\simeq0.06$--$0.12$. Above this region, $x_{\rm e}$ remains close to the solution without EPs (hereafter, NOEP) even where the total ionisation rate is enhanced. This behaviour is also visible in the vertical cuts at $R\simeq0.4$ au shown in Fig.~\ref{fig:chem_vertical}. The transition occurs close to the $\chi=1$ surface (Draine UV field), located at $N_{\rm H}\simeq5\times10^{23}\,\mathrm{cm^{-2}}$ in this model. This decoupling between $\zeta$ and $x_{\rm e}$ is central to the interpretation. Above the $\chi=1$ surface, the gas ionisation is still regulated by the UV radiation field. In this regime, the electron abundance is dominated by photoionisation of abundant atomic species and by recombination, so that an increase in the EP ionisation rate does not necessarily produce a significant increase in $x_{\rm e}$. Below $\chi=1$, the UV field becomes sub-dominant, and the chemistry enters a more molecular-ion-controlled regime, where the electron abundance responds more directly to the enhanced ionisation of $\mathrm{H_2}$ by EP. The chemical effect of EPs is therefore controlled not only by where they deposit energy, but also by whether local ionisation chemistry is UV driven or driven by high-energy ionisation agents. 

Now, we discuss the impact on chemical species, where we choose HCN and NH$_3$ as examples, as those molecules show the strongest response to EP ionisation. The lower panels of Figs.~\ref{fig:chem_ratio} and~\ref{fig:chem_vertical} show that the molecular response is species-dependent. HCN displays a non-monotonic behaviour. It is enhanced in the upper part of the EP-affected layer, approximately $N_{\rm H}\sim5\times10^{22}$--$10^{24}\,\mathrm{cm^{-2}}$ or $Z/R\simeq0.11$--$0.16$, but it is depleted deeper in the disc, around $N_{\rm H}\sim10^{24}$--$10^{25}\,\mathrm{cm^{-2}}$ or $Z/R\simeq0.08$--$0.11$. The vertical cuts confirm that the change of sign occurs close to the $\chi=1$ transition. The bottom-right panels show that NH$_3$ behaves differently; it is mostly depleted when EPs are included, with the strongest reduction occurring in the deeper EP-affected region, where $x_{\rm e}$ increases. The vertical profile shows that NH$_3$ follows the same broad transition as HCN, but with a much stronger depletion and a much weaker upper-layer enhancement.

A local reaction-network analysis at $R\simeq0.4$ au shows that the HCN enhancement is not primarily driven by direct EP ionisation or by $\mathrm{HCNH^+}$ recombination. The analysis identifies an EP-sensitive neutral route to HCN. The EP excitation and ionisation of $\mathrm{H_2}$ produce secondary UV photons through the Prasad--Tarafdar mechanism \citep{1983ApJ...267..603P} , which photodissociate CO and N $_2$ and enhance the C--CN--HCN pathway. The HCN network is further discussed in Appendix~\ref{app:hcn_ep_network}
This is a local chemical interpretation, the low-abundance layer at this radius does not produce the synthetic band-integrated excess. In the line emitting region, near $R=0.105$ au and $Z/R=0.13$, H$_2$+CN supplies about 97.7\% of HCN formation in both models. 

Large molecular abundance ratios do not by themselves identify the gas that dominates the emergent spectrum. At the cell closest to $R=0.4$ au and $Z/R=0.14$, $x_{\rm HCN}$ increases from $4.24\times10^{-17}$ to $8.56\times10^{-16}$, remaining very small in absolute terms. The absolute contours in Fig.~\ref{fig:chem_ratio} and the density-difference in Fig.~\ref{fig:absolute_material} distinguish this feature from the molecular reservoir. The location of the emergent emission is assessed separately below.

\subsubsection{Impact on observables}\label{sec:impactobservables}

The EP-induced chemical changes produce a selective observational response in the synthetic mid-infrared spectrum generated by \prodimo. Rather than affecting all tracers uniformly, EPs mainly modify specific sensitive species. In this section we identify the spectral features and line ratios that provide the best observational diagnostics of EP ionisation.

\paragraph{Synthetic JWST/MIRI spectra.}
 
  \begin{figure*}
 \centering
 
  \includegraphics[width=0.9\linewidth]{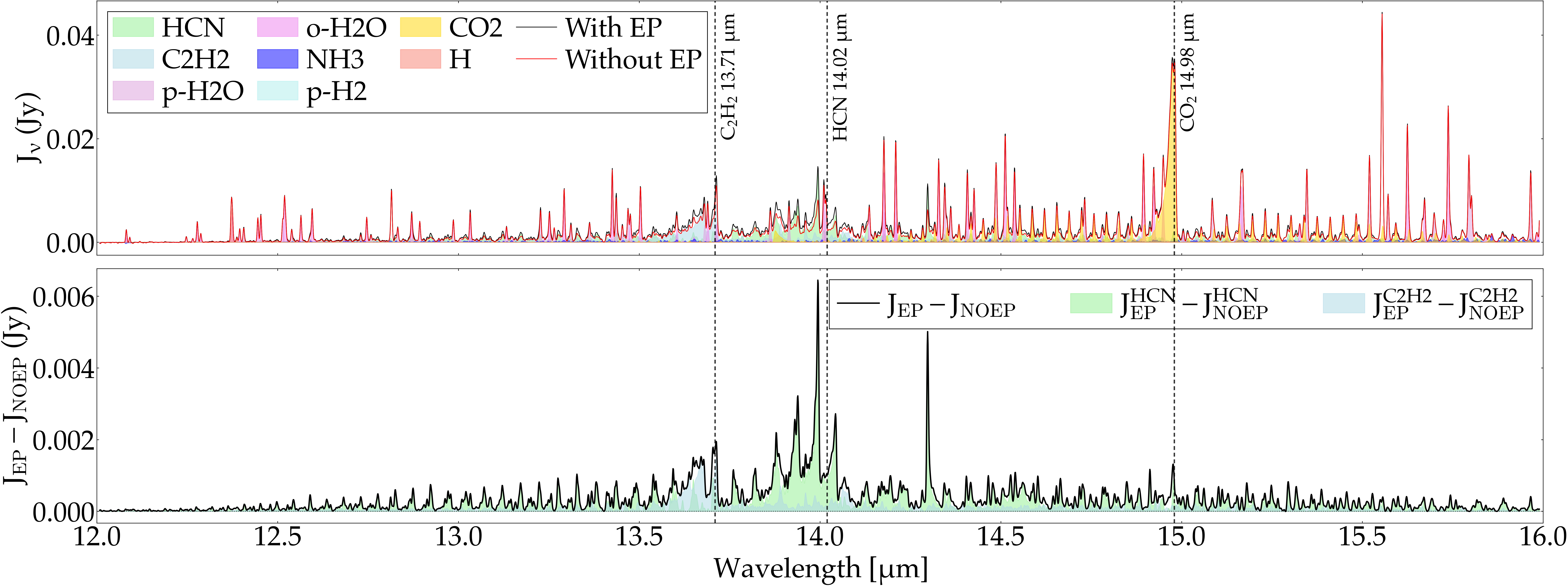}
 \caption{Synthetic JWST/MIRI spectra of the fiducial model in the $12-16\,\mu$ m range, comparing the model including EP ionisation (black) with the reference model without EPs (red). \textit{Top}: Spectra together with the contributions of the main emitting species, highlighting in particular HCN, C$_2$H$_2$, p-H$_2$O, o-H$_2$O, NH$_3$, CO$_2$, and H. \textit{Bottom}: Spectral difference, $J_{\rm EP}-J_{\rm NOEP}$, as a function of wavelength. The vertical dashed lines indicate the wavelength of the strongest peak of C$_2$H$_2$, HCN and CO$_2$. A separate weak-species zoom is shown in Fig.~\ref{fig:spectral_decomposition}.}
\label{fig:spec_fiducial_miri}
\end{figure*}
Figure~\ref{fig:spec_fiducial_miri} compares the synthetic spectra of the EP and NOEP models in the $12$–$16\,\mu$m range. This is a wavelength interval in which the differences are particularly well visible by eye in the fiducial model. The upper panel shows the two spectra together with the main emitting species contributing in this band. Besides the EP-sensitive tracers, such as HCN and C$_2$H$_2$, the spectrum also contains contributions from species such as H$_2$O, CO$_2$, and atomic H, which remain largely unchanged between the two models and, thus, they mainly trace the underlying warm molecular spectrum rather than the EP response itself. The lower panel displays the difference in intensity between the EP and NOEP spectra, $J_{\rm EP}-J_{\rm NOEP}$. The overall shape of the spectrum is preserved, and the EP effect is confined to a limited number of narrow features superimposed on an otherwise nearly unchanged spectral forest. The largest positive residuals are associated with HCN and C$_2$H$_2$. The strongest excess occurs around $\sim 14\,\mu$m, where the difference spectrum reaches $\sim 6\times10^{-3}$~Jy. Smaller but still visible positive residuals are also present near the C$_2$H$_2$ features around $13.6\,\mu$m. Thus, the spectral signature of EPs in the fiducial model is dominated by enhanced emission from nitrile and hydrocarbon tracers. This behaviour is consistent with the chemical results discussed above: EPs increase the abundance of HCN and C$_2$H$_2$ in the warm molecular atmosphere, and this abundance enhancement translates directly into stronger rovibrational emission in the MIRI range.

\paragraph{Line flux variations.}
This selective response is quantified by the relative variation of the integrated line fluxes in the $10$–$25\,\mu$m range, $(F_{\rm EP}-F_{\rm NOEP})/F_{\rm NOEP}$, where $F_{\rm EP}$ and $F_{\rm NOEP}$ are the integrated line flux of a given species in the model with and without EPs, respectively. The integrated line flux of a given species is defined as the sum of the fluxes of all its lines within this wavelength interval whose individual peak intensities exceed $10\,\mu$Jy , adopted here as a representative JWST detectability threshold. This quantity therefore traces the response of the observationally accessible mid-infrared emission.

Most species cluster close to zero, with variations due to EP typically less than a per cent.
Atomic and ionic tracers such as H, OH, Ne$^+$, Ne$^{++}$, Ar$^{++}$, and S$^{++}$ are essentially unaffected in the MIRI band.
The dominant positive response is seen for HCN, whose integrated flux increases by about $60\%$.
C$_2$H$_2$ is the second most affected species, with an enhancement of about $30\%$.
CO$_2$ shows a more modest positive variation (of only a few per cent), while NH$_3$ flux decreases by a similarly small amount.
Models that neglect EP ionisation may overestimate the NH$_3$ abundance and, consequently, its predicted line fluxes.
The inclusion of EPs may therefore help improve our understanding of the discrepancy with observations and could contribute to explaining why NH$_3$ lines have so far remained undetected while predicted by standard \prodimo models \citep{2026ESC....10.1329V}.

\paragraph{Line-emitting region.} 
The top-left panel of Fig.\ref{fig:chem_ratio} connects the predicted EP signature to the vertical origin of the JWST molecular tracers. The colour map shows $\zeta_{\rm EP}/\zeta_{\rm ref}$, while the contour indicates the emitting region the integrated HCN band between 10 and 25~$\mu$m in the EP model. We sum the native contributions of all 3253 HCN transitions in this interval. The contour marks the 5--95\% cumulative-flux interval in radius and, at each radius, the corresponding interval integrated vertically from the disc surface towards the midplane. These criteria apply separately in the two directions. The HCN band originates predominantly near the inner disc rim. Its radial 5--95\% interval extends from 0.07 to 0.13~au in the reference model and from 0.07 to 0.15~au in the EP model. Thus, the vertical abundance profiles in Appendix~\ref{app:OriginStructureHCNEmission} include cuts at approximately 0.078 and 0.105~au, together with the previously considered cut at 0.40~au. Shading indicates the vertical 5--95\% contribution interval of the integrated band. No emitting layer is shaded at 0.40~au, since this radius lies outside that interval in both models. At $R\simeq0.105$~au, the vertical contribution interval spans $z/R\simeq0.117$--$0.130$ in the reference model and $0.123$--$0.131$ in the EP model. The band thus samples the atmospheric increase in HCN abundance with the EP model. The emitting region is determined by the combined effects of molecular abundance, excitation, and line and dust opacity; neither the abundance maximum nor either reference surface alone defines its boundaries. Consequently, the abundance enhancement at 0.40~au is not representative of the region dominating the integrated HCN emission, and the band flux should not be assumed proportional to the total molecular column.
This geometry is important for interpreting the EP response. The strongest increase in $\zeta_{\rm EP}$ occurs somewhat deeper than the line-forming regions, mainly between $N_{\rm H}\sim5\times10^{23}$ and $5\times10^{24},\mathrm{cm^{-2}}$. The JWST tracers instead form slightly above this layer, near the transition where UV-driven and EP-driven chemistry overlap. They therefore do not directly probe the deepest region where the electron abundance is most affected by EPs, but rather the layer where EPs can modify molecular abundances while the ionisation balance remains partly buffered by the radiation field.

\paragraph{Line ratios as diagnostics.}

Because EP ionisation affects only a limited subset of tracers, line ratios offer a particularly sensitive way to isolate its spectroscopic signature. By comparing an EP-sensitive species to one that remains nearly unchanged, they amplify the differential chemical response while being less affected than absolute fluxes by source brightness, distance, or calibration uncertainties.
\begin{figure}[h!]
    \centering
    \includegraphics[width=0.9\linewidth]{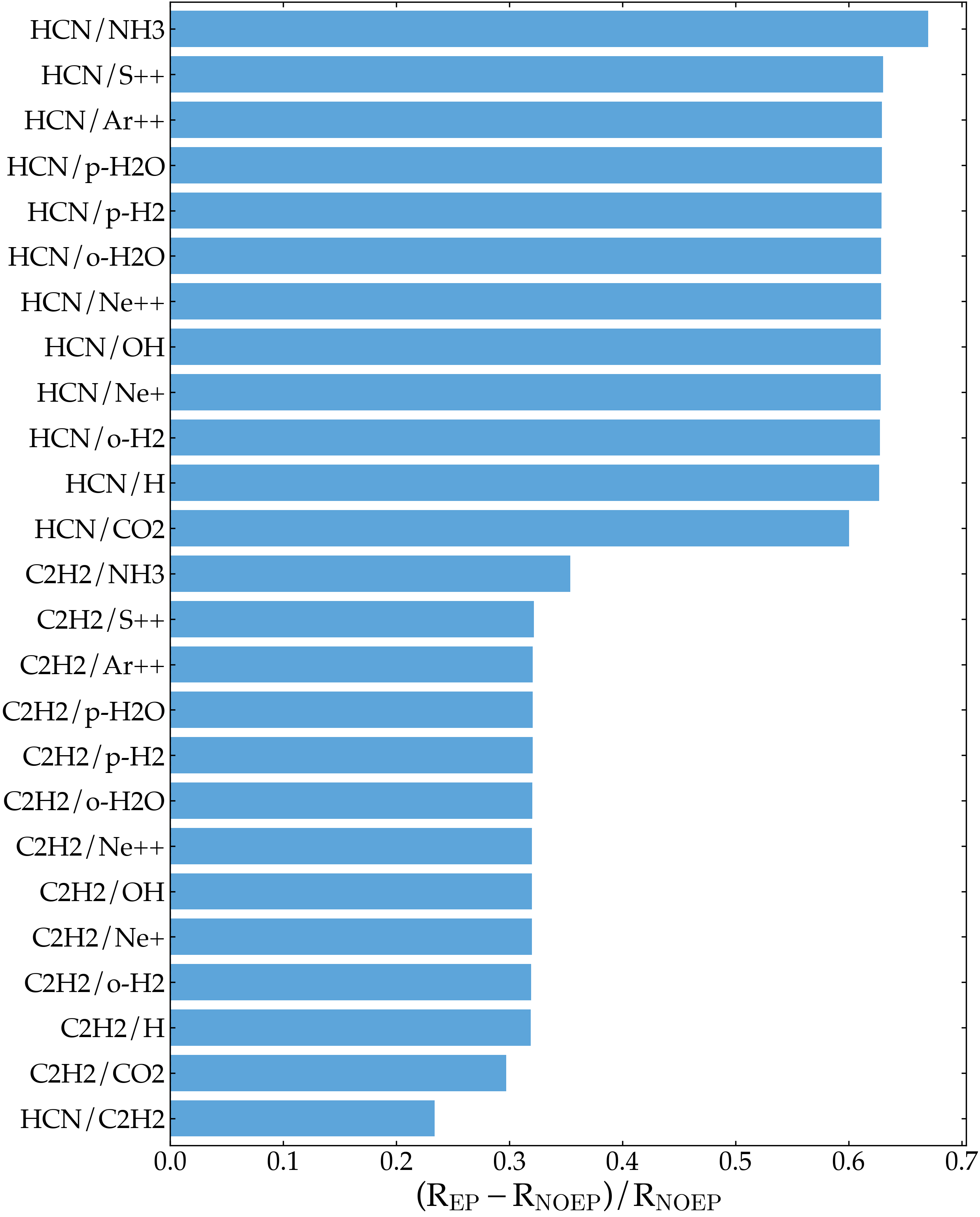}
    \caption{Relative variation of selected integrated line ratios in the $10-25\,\mu$m range for the fiducial model including EP ionisation. For each pair of species X/Y, the plotted quantity is $(R_{X/Y,\rm EP}-R_{X/Y,\rm NOEP})/R_{X/Y,\rm NOEP}$, where $R_{X/Y}=F_X/F_Y$ is the ratio of the integrated line fluxes of species X and Y.}
    \label{fig:lineratio_fiducial}
\end{figure}
Figure~\ref{fig:lineratio_fiducial} shows the relative variation of selected ratios,
$(R_{\rm EP}-R_{\rm NOEP})/R_{\rm NOEP}$,
for the fiducial model. Since HCN is the species with the strongest positive response, ratios involving HCN show the largest changes. The strongest case is HCN/NH$_3$, which increases by nearly $70\%$. Ratios such as HCN/H, HCN/OH, HCN/Ne$^+$, HCN/Ne$^{++}$, HCN/Ar$^{++}$, HCN/S$^{++}$, HCN/p-H$_2$O, and HCN/o-H$_2$O all increase by about $60$--$65\%$. In addition, HCN/CO$_2$ is slightly less sensitive, but still rises by nearly $60\%$.
Ratios based on C$_2$H$_2$ also increase, although more moderately, typically by $\sim 30$--$35\%$ relative to NH$_3$, OH, H, Ne$^+$, Ne$^{++}$, Ar$^{++}$, S$^{++}$, or the water lines. By contrast, HCN/C$_2$H$_2$ increases by only $\sim 20$--$25\%$. This smaller variation is expected, because both species are enhanced by EPs, so part of the signal cancels out in the ratio. Ratios involving HCN and NH$_3$ are particularly sensitive because the two species respond in opposite directions: HCN increases while NH$_3$ decreases. This would make HCN/NH$_3$ the most sensitive diagnostic among the ratios considered here. However, because NH$_3$ has not yet been robustly detected in these spectra, the ratios involving HCN/H$_2$O provide a more practical observational diagnostic, as both HCN and water are commonly detected.
Taken together, Figs.~\ref{fig:spec_fiducial_miri}--\ref{fig:lineratio_fiducial} show that the spectroscopic imprint of EP ionisation in the fiducial model is dominated by a small family of warm organic molecules.
The HCN band-emitting region lies in a region of strong EP ionisation compared to the reference sources ($\zeta_{\rm EP}/\zeta_{\rm ref}\approx1$) (see top-left panel of Fig.~\ref{fig:chem_ratio}). HCN is the clearest single-species tracer, and C$_2$H$_2$ provides a complementary, although weaker, signature. NH$_3$ yields the largest relative variation in the model ratios; however, it has not yet been definitively detected in protoplanetary discs \citep{2026ESC....10.1329V} and it is therefore less practical as a primary observational diagnostic at present. From an observational point of view, the most promising diagnostics are thus ratios involving HCN and species that are already commonly observed and only weakly affected by EPs, such as H$_2$O, or ratios involving HCN and C$_2$H$_2$, which compare two molecules formed in similar warm inner-disc regions but with different EP sensitivities.

\subsection{Parametric study: dependence on disc and EP properties}
We now extend the analysis beyond the fiducial model and examine how the EP ionisation signature depends on the underlying disc structure and on the adopted EP parameters.

\subsubsection{Relative variations of integrated line ratios due to EPs}
\label{sec:ratio_variation_EP}
The EP-induced chemical response depends on the underlying disc structure through the penetration of stellar UV radiation and the location of the warm molecular layer. Variations in the accretion luminosity and in the degree of dust settling shift the UV-dominated transition and therefore modify the extent of the region in which EPs can alter the chemistry. More generally, thermo-chemical models of inner protoplanetary discs have long highlighted the importance of the stellar radiation field and ionisation environment in setting the abundances of key organic tracers such as HCN and C$_2$H$_2$, whose emission arises from the warm molecular atmosphere of the planet-forming region \citep{2015A&A...582A..88W}. This result is consistent with recent thermo-chemical modelling of inner T Tauri discs by \citet{2026A&A...711A.255E}, who showed that the C$_2$H$_2$/H$_2$O emission ratio is not controlled solely by the elemental C/O ratio, but also depends sensitively on dust properties, UV shielding, and ionisation-driven chemistry. Their models demonstrate that C$_2$H$_2$ can remain bright even for solar C/O abundances when water efficiently shields hydrocarbons from photodissociation, while ionisation-driven processing of CO and H$_2$O regulates the balance between hydrocarbon formation and destruction by atomic oxygen. Our results extend this picture by showing that energetic particles provide an additional source of ionisation capable of modifying the chemistry within the UV-shielded molecular layer probed by JWST. A detailed description of the dependence of the parameters of our model grid on the disc chemistry is provided in Appendix~\ref{app:chem_variation_EP}.
A first result is that the selective rather than global EP-induced spectroscopic response is robust with varying parameters. In the intermediate- and high-luminosity models, the lines intensities of most species remain unchanged. This subset is dominated by carbon-bearing species, in particular HCN and hydrocarbons (C$_2$H$_2$ and C$_2$H$_4$), which are systematically enhanced, whereas NH$_3$ is decreased in all cases. The strength of the response depends on the underlying disc structure. The largest spread of line-flux variations and the number of species having their lines affected is found in the low-$L_{\rm acc}$ models, where EP ionisation has the strongest leverage on the chemistry of the warm molecular atmosphere. As the accretion luminosity increases, fewer species are affected but their intensity increase remains strong with increases of 60 to 80\% of the HCN lines for all parameter combinations. Variations in the dust-settling parameter slightly modulate the amplitude of the effect, with some models showing a broader range of enhanced and depleted tracers than others, especially in the high luminosity case.

\begin{figure*}
    \centering
    \includegraphics[width=0.9\linewidth]{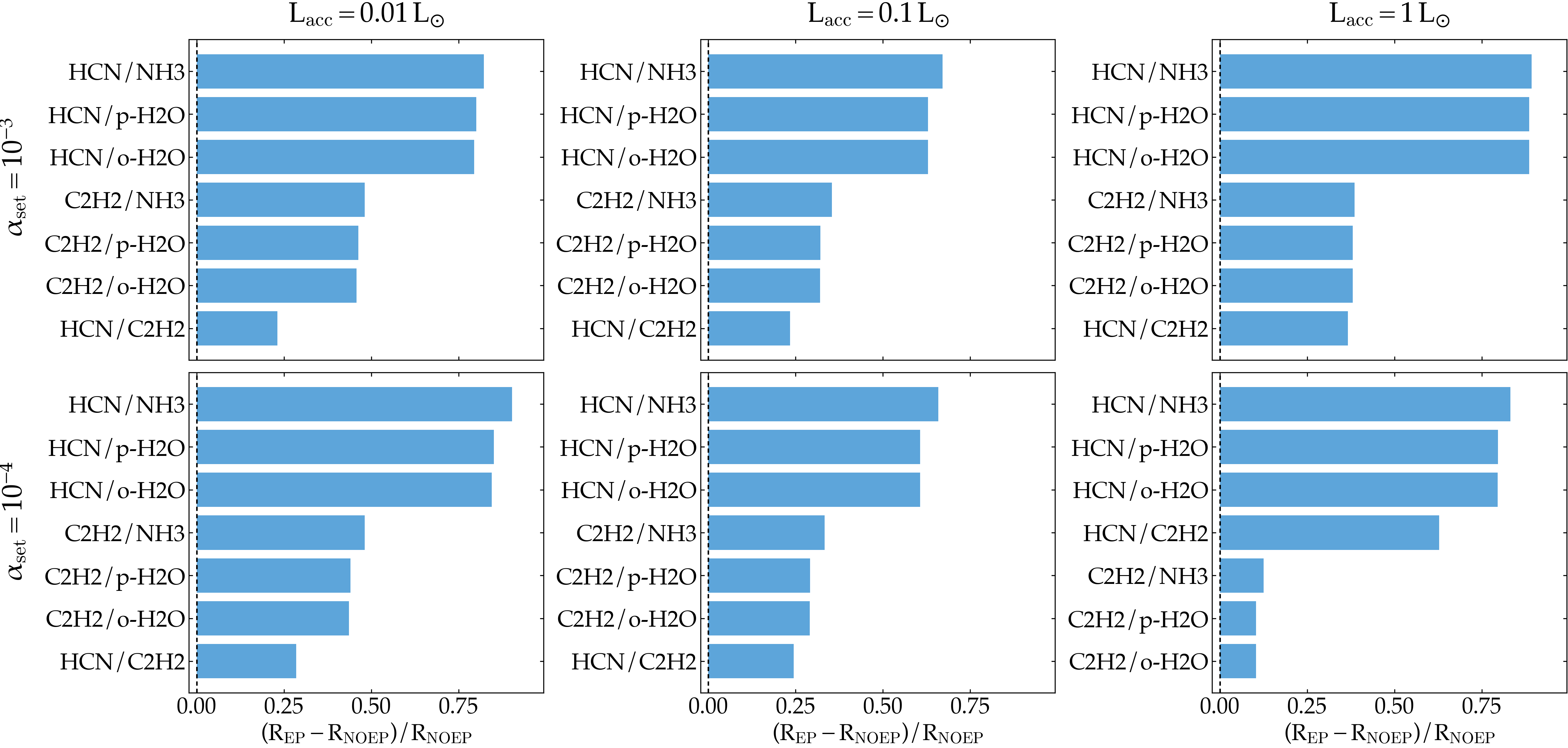}
    \caption{Relative variations of mid-infrared molecular line ratios in the $10$--$25\,\mu$m range due to EP ionisation. Each panel corresponds to a different combination of accretion luminosity and dust-settling parameters. The plotted quantity is $(R_{\rm EP}-R_{\rm NOEP})/R_{\rm NOEP}$, where $R$ denotes the ratio of the integrated line fluxes of two species.}
    \label{fig:LineRatioMIRI}
\end{figure*}

To quantify the differential spectroscopic response to EP ionisation, we consider the integrated line ratio between two species $X$ and $Y$, defined as $R_{X/Y} = F_X/F_Y$,
where $F_X$ and $F_Y$ are the integrated line fluxes of species $X$ and $Y$, respectively. We then define the relative variation of this ratio between the EP and NOEP models as $(R_{X/Y,\mathrm{EP}}-R_{X/Y,\mathrm{NOEP}})/R_{X/Y,\mathrm{NOEP}}$.
In Fig.~\ref{fig:LineRatioMIRI}, this quantity is shown for a selected set of species pairs and each label of the form "X/Y" denotes the relative variation of the integrated line flux ratio of species X to species Y. EP ionisation produces large and highly structured changes in the integrated mid-infrared line ratios over the $10$--$25\,\mu$m range. As shown in Fig.~\ref{fig:LineRatioMIRI}, the response follows a clear hierarchy that is recovered over the entire grid of accretion luminosities and dust-settling parameters. The systematic enhancement of ratios with HCN in the numerator is robust of the whole set of parameters. In nearly all models, HCN/H$_2$O ratios belong to the strongest diagnostics, with typical relative variations of 60-80\%. Ratios involving C$_2$H$_2$ show the same qualitative behaviour, but with more moderate amplitudes, between 30-50\%. They are consistently enhanced across the grid, indicating that hydrocarbon emission also responds to the additional ionisation, although less strongly than HCN. By contrast, NH$_3$ tends to weaken in relative terms, as shown by the appearance of HCN/NH$_3$ as the largest positive variations. Since NH$_3$ lines have not yet been clearly detected in protoplanetary discs, ratios involving more commonly observed species such as H$_2$O may currently offer more practical diagnostics, even if NH$_3$ remains chemically very informative in the models. Most of the grid follows this common pattern, which establishes persistence of the EP response across this grid, without removing the composition and irradiation degeneracies discussed in Sect.~\ref{sec:xray_co_tests}. 
Overall, the grid confirms that molecular line ratios provide one of the clearest observational diagnostics of EP-driven chemistry across a broad range of accretion luminosities and settling prescriptions. This links our results to recent JWST modelling studies \citep{woitke2024}, which show that H$_2$O, HCN, and C$_2$H$_2$ line ratios are sensitive probes of inner-disc chemistry. Our grid shows that EP ionisation can modify these same diagnostics at fixed elemental abundances, making molecular line ratios a promising tracer of EP-driven chemistry.

\subsubsection{Sensitivity tests of X-ray luminosity and elemental C/O}
\label{sec:xray_co_tests}
To assess whether the molecular response is specific to EPs, we varied the X-ray luminosity and elemental C/O ratio around their fiducial values, $L_{\rm X,fid}=2\times10^{30}$~erg~s$^{-1}$ and C/O$=0.457$. We first compared matched EP and NOEP models for three backgrounds: the fiducial model, half the fiducial X-ray luminosity, and C/O$=0.8$. Carbon was increased at fixed oxygen abundance. The prescribed EP ionisation map was retained, so these tests probe the thermo-chemical response to the modified background rather than changes in particle acceleration or transport. Within each comparison, we sum the same transitions between 10 and 25~$\mu$m, selected to reach a Gaussian peak of $10\,\mu$Jy at resolving power 3000 in at least one model.
EPs enhance both HCN and C$_2$H$_2$ emission in all three backgrounds (Table~\ref{tab:controlled}). The HCN enhancement remains substantial, ranging from approximately 50 to 80\%, while the C$_2$H$_2$ response is weaker. NH$_3$ emission decreases more strongly at higher C/O, whereas CO$_2$ changes little. The selective molecular response to EPs therefore persists across these tests, although its amplitude depends on irradiation and composition.

\begin{table}
\caption{EP-induced changes in integrated line flux, $100(F_{\rm EP}/F_{\rm NOEP}-1)$, relative to the NOEP model at the same background. }
\label{tab:controlled}
\centering
\begin{tabular}{lrrrr}
\hline\hline
Background & HCN & C$_2$H$_2$ & NH$_3$ & CO$_2$\\
\hline
Fiducial & $+62\%$ & $+32\%$ & $-2\%$ & $+2\%$\\
Half $L_{\rm X,fid}$ & $+80\%$ & $+40\%$ & $-1\%$ & $+2\%$\\
C/O$=0.8$ & $+54\%$ & $+38\%$ & $-13\%$ & $+2\%$\\
\hline
\end{tabular}
\end{table}

Changes in the background can nevertheless mimic some EP signatures. Increasing C/O without EPs brightens both HCN and C$_2$H$_2$ and reduces NH$_3$ emission. The resulting increase in HCN/NH$_3$ is comparable to that produced by fiducial EPs. Neither an enhanced HCN flux nor this ratio alone can identify the presence of EPs. We extended the comparison to three times the fiducial X-ray luminosity, an intermediate C/O ratio of 0.65, and the combined increase in X-ray luminosity and C/O. Together with the existing EP model at higher X-ray luminosity and the EP-normalisation sequence, this gives 13 models. The common transition selection was updated across this extended set using the same criterion. Table~\ref{tab:extended_degeneracy} summarises the main comparisons, all relative to the fiducial NOEP model.

\begin{table*}
\centering
\caption{Changes in integrated molecular line fluxes and in the HCN/C$_2$H$_2$ flux ratio relative to the fiducial NOEP model. }
\label{tab:extended_degeneracy}
\begin{tabular}{lrrr}
\hline\hline
Model & HCN & C$_2$H$_2$ & HCN/C$_2$H$_2$\\
\hline
Fiducial with EPs ($\kappa'=1$) & $+62\%$ & $+32\%$ & $+23\%$\\
Without EPs, $L_{\rm X,fid}/2$ & $-11\%$ & $-12\%$ & $+2\%$\\
Without EPs, $3L_{\rm X,fid}$ & $+17\%$ & $+22\%$ & $-4\%$\\
Without EPs, C/O$=0.65$ & $+20\%$ & $+25\%$ & $-4\%$\\
Without EPs, C/O$=0.8$ & $+39\%$ & $+43\%$ & $-3\%$\\
Without EPs, $3L_{\rm X,fid}$ and C/O$=0.8$ & $+59\%$ & $+72\%$ & $-7\%$\\
\hline
\end{tabular}
\end{table*}

The combined X-ray and C/O increase produces approximately the same HCN brightening as fiducial EPs, about 60\%, but a much stronger C$_2$H$_2$ response: approximately 70\%, compared with 30\% for EPs. Consequently, HCN/C$_2$H$_2$ increases by about 23\% with fiducial EPs but decreases by about 7\% in the combined NOEP case. Increasing either X-ray luminosity or C/O separately likewise favours C$_2$H$_2$ slightly more than HCN. Halving the X-ray luminosity instead weakens both bands and changes their ratio only slightly. The relative response of these two molecules therefore distinguishes the tested scenarios more effectively than the HCN enhancement alone. HCN/C$_2$H$_2$ is thus a promising differential diagnostic within the explored grid. Independent constraints on X-ray luminosity and complementary molecular tracers could further restrict competing interpretations. However, these sensitivity tests do not establish a unique EP diagnostic, as the grid is sparse, the irradiation spectrum and EP distribution are prescribed, and observational and model uncertainties have not been propagated. All tested compositions also remain below C/O$=1$, so the EP response in carbon-rich gas is not constrained here. At lower $\kappa'$, the weaker differential response further reduces the distinction from variations in the background disc parameters.

\subsubsection{Regimes of EP detectability}

To assess under which conditions EP-induced chemical changes may translate into observable spectroscopic signatures, we examined how the integrated line flux variations depend on $\kappa'=\gamma\kappa$, assuming the fiducial disc properties used in Sect. \ref{sec:resultfiducialmodel}. As discussed in the previous sections, with the reference EP efficiency, $\kappa'=1$, the spectroscopic impact is strong. For example the HCN integrated line flux increases by about 60\%, while C$_2$H$_2$ rises by $\sim 30\%$. Such variations are large and should be readily detectable with JWST for sufficiently bright sources. For $\kappa'=0.1$, the HCN enhancement remains substantial, at about 20\%, and C$_2$H$_2$ still increases by nearly 10\%. This level of variation should remain within the reach of JWST, especially for strong molecular bands and in comparative analyses between models with and without EP ionisation. For $\kappa'=0.05$, the HCN flux still increases by about 12\%, while C$_2$H$_2$ varies at the level of a few per cent. This case appears to mark the lower end of detectability. A $\sim 10\%$ enhancement in one of the strongest mid-infrared tracer, such as HCN and (i.e. a change of a few per cent in C$_2$H$_2$) should still be measurable with JWST under favourable observational conditions \mbox{\citep{2025AJ....169...67L}}. We therefore identify $\kappa' \gtrsim 0.05$ as the regime in which EP-induced spectroscopic signatures are expected to be observationally accessible. In this low-$\kappa'$ regime, EP ionisation may still be chemically relevant, but its direct spectroscopic imprint is expected to remain below practical detection thresholds for JWST.

\section{Discussion}

The results presented here strengthen the idea that locally accelerated EPs should now be regarded as a relevant disc-internal ionisation source. In Paper~I, turbulence-induced magnetic reconnection was shown to produce EP ionisation rates capable of exceeding X-rays and GCRs over extended regions of the disc atmosphere and intermediate layers. The present work shows that this additional ionisation does not simply rescale the existing chemical structure, but instead produces a vertically stratified response in the warm molecular atmosphere and leaves a selective imprint on the synthetic mid-infrared spectrum.

\subsection{Decoupling between observable chemistry and dynamical ionisation response.}
A central result is that the EP impact cannot be inferred from the total ionisation rate alone. In the fiducial model, the layer over which EPs enhance $\zeta$ is broader than the layer over which the electron abundance responds significantly. The relevant transition occurs near the $\chi \simeq 1$ surface, which separates a UV-regulated regime from a more shielded molecular-ion regime where ion-molecule chemistry and recombination become directly sensitive to the additional ionisation. This has direct consequences for the interpretation of inner-disc chemistry. 

The systematic enhancement of HCN and C$_2$H$_2$, together with the depletion of NH$_3$, suggests that EPs favour a chemistry in which nitriles and hydrocarbons are strengthened in the observable warm molecular atmosphere, while more fragile nitrogen carriers are suppressed at greater depth. EP ionisation may therefore contribute to the chemical diversity observed in inner discs and should be considered alongside dust evolution, transport, and abundance effects, even if it is unlikely to explain the full diversity on its own. At the same time, the quantity most relevant for disc dynamics is the electron fraction, $x_{\rm e}$, because it controls the magnetic coupling of the gas. In our models, however, the strongest EP-driven increase in $x_{\rm e}$ occurs mainly below the $\chi \simeq 1$ surface, in a deeper and more shielded layer than the one currently accessible to mid-infrared tracers. By contrast, the acceleration region itself lies higher in the atmosphere, where the free-electron abundance is already set primarily by UV photoionisation and remains essentially unaffected by the additional EP ionisation. In this upper layer, the X-ray ionisation rate also exceeds the EP ionisation rate, so that even in the absence of UV photoionisation, X-rays rather than EPs would dominate the ionisation balance. This means that, within the present framework, no significant feedback on the acceleration process is expected: EPs modify the ionisation state mainly after leaving their production region, not at the location where the turbulent magnetic reconnection operates. 

The present results therefore provide a way to constrain observationally the EP imprint in the warm molecular atmosphere, where the chemical response is visible, while the substantial effect predicted for the deeper ionisation structure remains primarily theoretical. Its dynamical consequences, such as changes in magnetic diffusivities, angular-momentum transport, or the extent of MRI-active layers, cannot yet be tested directly from current JWST observations. The picture that emerges is thus vertically stratified: the location of the molecular emission must be assessed with line contributions, whereas the strongest electron response follows the more shielded, ionisation-sensitive layers. Chemical observables and dynamical consequences are therefore not expected to peak in the same layer. Constraining the latter will require either tracers sensitive to deeper disc regions or coupled thermo-chemical and non-ideal MHD models capable of linking the observable chemistry to the hidden ionisation structure.

\subsection{Limitations and perspectives}

The present framework is intended as a first step towards connecting disc-internal EP acceleration, thermo-chemical structure, and infrared observables. Therefore, it relies on several simplifying assumptions.

A first set of caveats concerns the EP source itself. The non-thermal component is normalised through $\kappa'=\gamma\kappa$; the injection efficiency $\kappa$ and the power-rescaling factor $\gamma$ encode several uncertainties: the fraction of dissipated magnetic energy channelled into particles rather than heat, the partition between electrons and protons, and the fraction of turbulent power that is actually converted into reconnection-driven acceleration.
In that sense, $\kappa$ should not be interpreted as a directly measured efficiency, but rather as a phenomenological parameter that captures unresolved microphysics.
A more physical estimate of $\kappa$, together with a more explicit species-dependent treatment of particle injection and acceleration, will require dedicated modelling of the underlying reconnection microphysics.
For instance by performing dedicated particle-in-cell simulations with parameters reflecting the ambient medium (plasma beta parameter and magnetisation).

A second limitation concerns particle transport. As in Paper~I, EP propagation is treated in the continuous slowing-down approximation. This is well suited to the column-density range that dominates the chemical response discussed here, but it neglects pitch-angle scattering, spatial diffusion, and discrete catastrophic losses. Likewise, the propagation geometry is simplified, and the present calculations do not include the effects of field-line wandering or stochastic transport in a turbulent magnetic field \citep{2021MNRAS.506.1128S}. These approximations are acceptable for a first exploration of the thermo-chemical consequences of EP ionisation, but they may become important when attempting to predict the detailed vertical distribution of ionisation at very large column density or in more complex magnetic field geometries. Their net effect is not straightforward to predict. On the one hand, scattering and stochastic transport may increase the effective path length travelled by the particles, enhancing energy losses and therefore reducing the maximum depth they can reach. On the other hand, field-line wandering and spatial diffusion could allow EPs to spread over a more extended region of the disc than in the present 1D treatment, redistributing the ionisation radially as well as vertically.

A third group of caveats concerns the thermo-chemical response itself. The disc structure is treated as stationary, and EP ionisation is introduced as a post-processing source term rather than being coupled self-consistently to the dynamical evolution of the gas, the turbulence, or the magnetic coupling.
In particular, although the strongest increase in electron fraction occurs in the deeper molecular atmosphere, where it could in principle modify the non-ideal MHD properties of the gas, the present models do not follow any feedback on magnetic diffusivities, angular-momentum transport, or the vertical extent of MRI-active layers. As already noted above, however, feedback on the acceleration process itself is expected to remain negligible, because the free-electron abundance is essentially unchanged in the acceleration region. The main uncertainty therefore concerns the deeper dynamical response of the disc, not the validity of the EP source term at its origin. Testing these consequences will require dedicated non-ideal MHD calculations including EP ionisation and transport self-consistently.

Numerical convergence is an additional limitation.
In the fiducial HCN-ratio map, 29 cells differ by more than one dex from their eight-neighbour median. At those cells, the median thermal-balance residual $|\sum\Gamma/\sum\Lambda-1|$ is 0.030\% without EPs and 0.015\% with EPs, with maxima of 0.082\% and 0.072\%, the thermal imbalance is negligible. In each fiducial, half-$L_{\rm X}$ and C/O=0.8 pair, excluding the existing HCN contributions from all annuli containing flagged features changes the EP enhancement by less than 0.1 percentage point. This demonstrates their small direct band contribution, but does not bound indirect opacity effects. 

Repeated calculations at lower resolution of the models above, give stable integrated fluxes, while some vertical molecular columns differ substantially. Near $R=1.22$ au the total HCN columns agree to about 0.015\% in each model, but this agreement does not extend to all radii. The column profiles must therefore be treated as grid-dependent diagnostics.

A $200\times200$ fiducial NOEP/EP pair, with twice as many inner-rim points, was computed to investigate the isolated spatial features. The fraction of cells flagged by our neighbour-based criterion decreases from 0.29\% to 0.13\% at higher resolution. Because the criterion probes a smaller physical scale on the finer grid, this decrease does not establish numerical convergence. Substantial local variations are also present in the high-resolution NOEP model, independently of the prescribed EP map; for example, the HCN vertical column decreases by a factor of $\sim3.6$ near 1.22 au. These features have already been observed in, for instance, \citet{2026A&A...711A.255E}. Therefore, this refinement neither eliminates the features nor identifies their origin, and we refrain from interpreting the isolated structures in the EP/NOEP ratio maps.

A final limitation is observational. The quoted model-sensitivity scales do not constitute calibrated instrumental detection thresholds.
In practice, whether an EP signature can be recovered depends not only on the intrinsic line-flux variation, but also on source brightness, spectral resolution, line blending, continuum subtraction, and the details of the observing set-up.
Therefore, the present estimates are best viewed as a proof-of-concept to observational accessibility. The main robust prediction of the present work is thus the chemical and spectroscopic effect of EP ionisation, whereas the thermal and dynamical consequences remain more model-dependent.

Within the scope set by these limitations, the main result of this study is that locally accelerated EPs can leave a selective and potentially observable imprint on the warm molecular atmosphere. The observational diagnostics developed here provide a first-order framework for identifying EP signatures and a foundation for future, more self-consistent models coupling particle acceleration, transport, chemistry, and non-ideal MHD to assess their dynamical role.

Future work will focus on improving the physical description of EP production and transport, in particular by constraining the acceleration efficiency $\kappa$, moving beyond the continuous slowing-down approximation, and coupling EP ionisation self-consistently to \prodimo. The role of upward-propagating EPs in maintaining the ionisation required for molecular MHD outflows and jets will also be explored. Finally, the model should be extended to younger, more actively accreting systems, as well as to more massive young stellar objects. The HCN- and C$_2$H$_2$-based diagnostics proposed here will be tested against existing and forthcoming JWST observations.

\section{Conclusion}

In this work, we investigate the thermo-chemical and observational consequences of ionisation by EPs accelerated in situ by turbulence-induced magnetic reconnection in protoplanetary discs. Building on the EP ionisation framework developed in \mbox{\citet{2026A&A...706A.233B}}, we coupled the resulting ionisation rates to \prodimo disc models to determine how this additional internal ionisation source modifies the warm molecular atmosphere and its infrared tracers. Our main conclusions are as follows.

\begin{enumerate}
\item The EP ionisation produces a vertically stratified response rather than a uniform increase in electron fraction and molecular abundances. The EP-enhanced ionisation layer is broader than the region where $x_{\rm e}$ responds significantly, in regions where the UV radiation field drops below the ISM value ($\chi\simeq1$). In the region above this surface, the electron fraction remains UV-dominated while EP-generated secondary UV photons enhance neutral species such as HCN and C$_2$H$_2$; below it, the attenuation of stellar UV makes the free-electron and molecular-ion abundances more directly sensitive to EP ionisation. The electron-abundance response and the molecular emitting layers do not coincide, so molecular spectra probe the observable chemical imprint of EPs rather than their entire influence on the ionisation structure.

\item The fiducial selected HCN emission arises predominantly at $R<0.3$ au; its vertical origin depends on the transition and must be distinguished from large relative changes at negligible abundance. In that layer, EPs selectively affect the chemistry of a limited set of molecules rather than producing a global spectroscopic brightening. HCN is systematically enhanced and emerges as the strongest single-species tracer, C$_2$H$_2$ shows a weaker but robust enhancement, and NH$_3$ is generally depleted. In the fiducial model, the integrated HCN line flux increases by up to $\sim 60\%$, while C$_2$H$_2$ is enhanced at the $\sim 30\%$ level. These variations are large enough to be accessible to JWST for favourable sources.

\item The spectroscopic response remains selective and robust across the explored grid of accretion luminosities and dust-settling parameters. Although the detailed amplitudes vary with the underlying disc structure, the same hierarchy of tracers is recovered throughout the parameter space. In particular, ratios involving HCN consistently provide the clearest observational diagnostics of EP-driven chemistry.
The HCN enhancement persists across the tested irradiation and composition backgrounds: it reaches about 80\% at half the fiducial X-ray luminosity and 54\% at C/O=0.8. The explored accretion-luminosity and dust-settling models likewise retain a selective response, supporting the HCN/C$_2$H$_2$ flux ratio as a promising tracer of EP-sensitive chemistry.

\item The detectability study suggests that EP-induced spectroscopic signatures remain observable for $\kappa'\gtrsim0.05$, whereas for lower efficiencies the chemical effects may still be present but their direct spectroscopic imprint becomes difficult to isolate robustly. This threshold is model-dependent.

\item EPs accelerated by turbulence-induced magnetic reconnection should be regarded as a structured internal component of the disc ionisation budget, distinct from UV, X-rays, and GCRs in terms of both geometry and depth of influence. In this sense, they provide a physically motivated additional ingredient for thermo-chemical models of planet-forming discs and may contribute to the chemical diversity now revealed by JWST, even if they are unlikely to be the only explanation.
\end{enumerate}

Taken together, these results show that locally accelerated EPs can leave observable chemical signatures in the warm inner disc and should be included in the interpretation of infrared spectra of planet-forming systems. At the same time, they point to a broader implication: the region where EPs are observable is not necessarily the region where their dynamical impact is strongest. Future progress will therefore require both improved observational diagnostics and more self-consistent coupled models linking EP ionisation, chemistry, and non-ideal MHD disc evolution. In particular, promising next steps include extending the model grid, refining the treatment of EP transport and energetics, and testing the predicted HCN- and C$_2$H$_2$-based diagnostics directly against JWST observations. A further natural extension is to investigate the upward-propagating EP component and its possible role in sustaining the ionisation required for molecular MHD outflows.

\section*{Data availability}\label{DataAvailability}

The original analysis scripts are available at the repository below.
\url{https://github.com/ValentinBrunn/EP_turbulent_magnetic_reconnection_Feedback_on_chemistry}.
The ProDiMo model outputs are not included in the repository because of their size, but are available from the corresponding author upon request.

\begin{acknowledgements}
V.B., D.G. and M.P. acknowledge the INAF grant 2023 MERCATOR (``MultiwavelEngth signatuRes of Cosmic rAys in sTar-fOrming Regions'' and INAF grant 2024 PIPID ("Probing Ionisation Processes In Discs'');
CHR acknowledges the support of the Deutsche Forschungsgemeinschaft (DFG, German Research Foundation) Research Unit ``Transition discs'' - 325594231. CHR is grateful for support from the Max Planck Society.
\end{acknowledgements}

\bibliographystyle{aa}
\bibliography{biblio}

\appendix
\section{Effects of turbulent dust mixing in the reference settling model}
\label{app:alpha_effect}

In this section we examine the impact of turbulent grain mixing using the \citet{2019A&A...625A.108R} settling prescription, adopted here as the reference model. This formalism produces a vertically structured redistribution of grains that differs significantly from the classical \citet{1995Icar..114..237D} approach and has recently been advocated as a standard framework for protoplanetary disc modelling \citep{woitke2024}.

\begin{figure*}
\centering
 
  \includegraphics[width=0.9\linewidth]{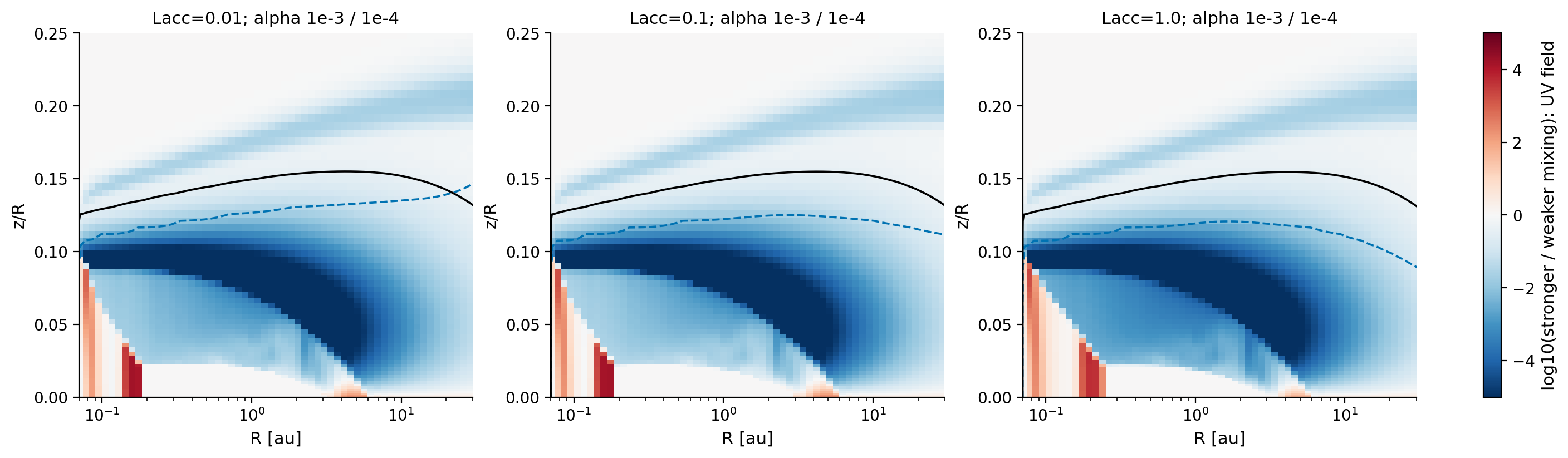}
 \caption{Logarithm to base ten of the local UV-field ratio for stronger over weaker dust mixing ($\alpha_{\rm set}=10^{-3}$ over $10^{-4}$) , at the indicated accretion luminosities, from left to right $L_{\rm acc}=0.01$, $0.1$, and $1\,L_\odot$. Blue dashed and black contours mark the reference $\chi=1$ and effective $A_V=1$ surfaces.}
\label{fig:gridchiref}
\end{figure*}

Figure~\ref{fig:gridchiref} shows the ratio of the local UV radiation field between the two turbulence cases, $\alpha_{\rm set}=10^{-3}$ and $10^{-4}$, for three accretion luminosities. Increasing $\alpha_{\rm set}$ enhances the vertical diffusion of small grains and lifts them to higher altitudes. As a result, the dust opacity in the intermediate layers increases and the stellar UV field is strongly attenuated. In the $\alpha_{\rm set}=10^{-3}$ models, the UV flux is reduced by more than five orders of magnitude relative to the $\alpha_{\rm set}=10^{-4}$ case over the column-density range $N_{\rm H}\sim5\times10^{23}$--$5\times10^{24}\,\mathrm{cm^{-2}}$. This attenuation extends from radii of the order of $\sim0.3$ au out to several tens of au and follows the intermediate layer where the disc transitions from optically thin to optically thick in the FUV. The turbulence parameter therefore does not merely change the local dust scale height, but significantly reshapes the radiative structure of the disc. Physically, stronger turbulent mixing redistributes small grains towards the disc atmosphere and shifts the effective UV photosphere upward. The enhanced shielding reduces the penetration depth of stellar UV photons and compresses the photochemically active layer towards lower column densities.

\begin{figure*}
\centering
  \includegraphics[width=0.9\linewidth]{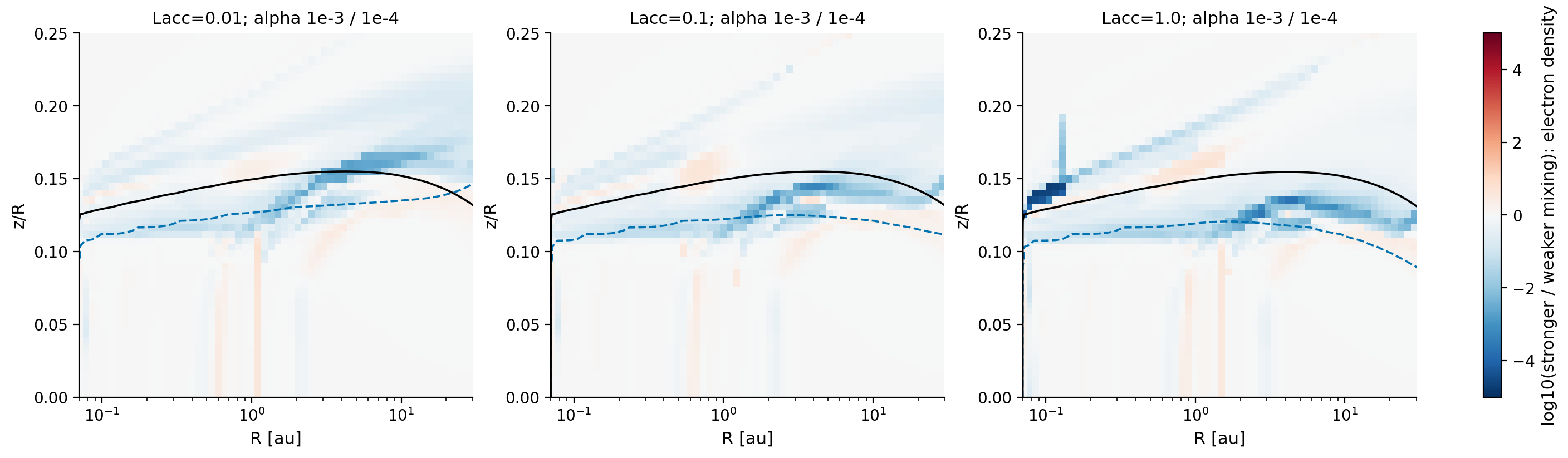}
 \caption{Same as Fig.~\ref{fig:gridchiref} but for the electron density.}
\label{fig:gridelectronref}
\end{figure*}

Figure~\ref{fig:gridelectronref} shows the corresponding ratio of the electron abundance between the two turbulence cases. The response of $n_{\rm e}$ does not exactly mirror the reduction of the UV field. The main decrease in electron abundance is confined to the layers where the UV field is still important, that is, roughly where $\chi>1$, corresponding to column densities $N_{\rm H}\lesssim5\times10^{23}\,\mathrm{cm^{-2}}$. In these regions, photoionisation of atomic carbon and metals sustains a partially ionised surface layer. When the UV field is attenuated by several orders of magnitude because of the increased dust opacity, the production of photoelectrons is efficiently reduced, and the ionised surface layer becomes thinner and less ionised. At higher column densities, where the UV field is already strongly attenuated and $\chi<1$, the electron abundance becomes much less sensitive to further reductions in the UV flux. In this regime, the ionisation balance is increasingly controlled by non-UV processes and by recombination on grains, so that changes in $\alpha_{\rm set}$ do not translate into a proportional change in $n_{\rm e}$. This behaviour is seen systematically across all explored accretion luminosities.

Taken together, these results show that turbulent mixing, through its effect on the vertical redistribution of dust, can strongly suppress UV-driven ionisation in the intermediate disc layers. At the same time, turbulence is also expected to play an active role in accelerating EPs through magnetic reconnection and stochastic processes in magnetised flows. These particles provide an additional, non-photonic ionisation source capable of penetrating to higher column densities than UV photons. This dual role of turbulence, namely suppressing UV-driven ionisation through enhanced shielding while potentially generating a secondary ionisation channel through EP acceleration, motivates the investigation of EP-induced chemistry presented in the main text.

\section{{Semi-analytic propagation model}}\label{app:semianalytic}
In addition to the full transport calculation described in Sect.~\ref{sec:epionisation}, we introduce a semi-analytic approximation designed to reproduce the main trends of the Paper~I framework at much lower computational cost. This simplified treatment is not used in the present paper, but is presented as a practical formulation that can be more easily coupled to thermo-chemical disc models.
The method combines three ingredients: the identification of local acceleration sites from the disc physical structure, an analytic estimate of the injected non-thermal particle population, and a simplified description of particle propagation and collisional losses through the gas.
In this way, it provides a direct estimate of the EP ionisation rate as a function of radius and vertical column density.
At each position, the local gas temperature, hydrogen nuclei density, electron abundance, and vertical column density are taken from the underlying disc model.
These quantities are then used to reconstruct the magnetic and turbulent properties of the gas following the same prescriptions as in Paper~I.
Together, these quantities determine the effective turbulent stress that allow us to identify the regions where EP acceleration by MRI-driven turbulence is expected to operate.
As in Paper~I, the maximum particle energy is set by the minimum between a finite-time acceleration constraint and a confinement constraint.
Only cells in which the maximum energy exceeds a prescribed threshold, and where the gas density remains sufficiently high, are retained as effective acceleration sites.
The non-thermal particle population is then estimated from the local thermal reservoir.
Seed particles are assumed to originate from the high-energy tail of the local Maxwellian distribution, and the injected non-thermal density is derived from the local acceleration efficiency and energy budget.
This provides an analytic estimate of the stationary turbulent particle distribution, without explicitly solving the transport equation in momentum space.
The corresponding differential particle flux is finally coupled to an analytic prescription for energy losses and penetration depth.
Rather than following the detailed propagated spectrum, as is done in Paper~I, the semi-analytic treatment uses approximate parametrised loss functions and range functions to estimate how the locally accelerated particles deposit their energy as a function of vertical column density.
This yields a computationally inexpensive approximation to the local EP ionisation rate and can therefore serve as a convenient interface between reconnection-based EP acceleration models and thermo-chemical disc calculations.
The detailed formulation is provided bellow.

\begin{figure}
    \centering
    \includegraphics[width=0.9\linewidth]{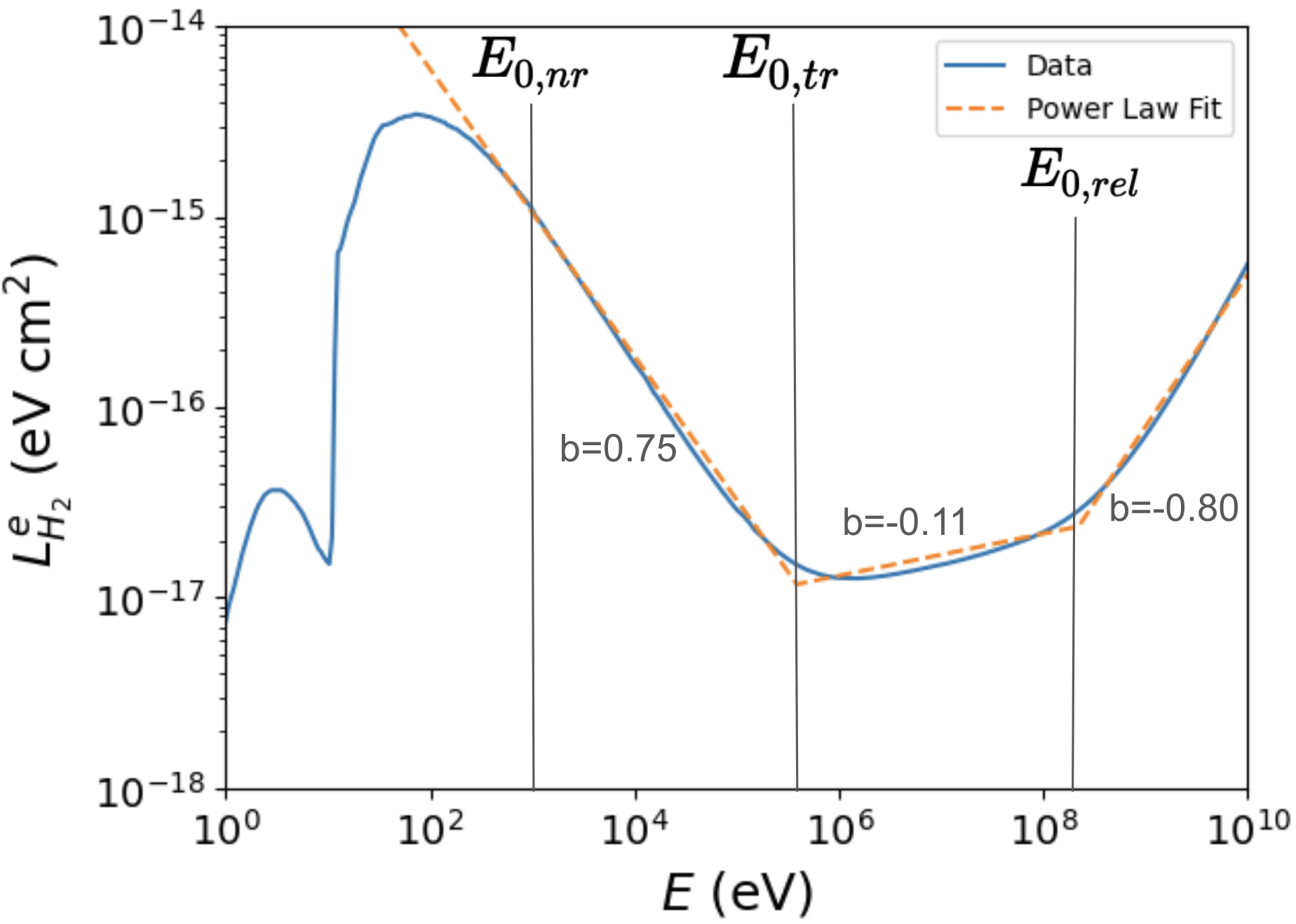}
    \caption{Electron energy-loss function in H$_2$, $L^{e}_{\mathrm{H}_2}$, as a function of particle energy. The solid blue curve shows the loss-function adopted in Paper I, while the orange dashed curve shows the piecewise power-law approximation used in the semi-analytic model. Vertical black lines mark the characteristic energies $E_{0,\mathrm{nr}}$, $E_{0,\mathrm{tr}}$, and $E_{0,\mathrm{rel}}$, which delimit the non-relativistic, trans-relativistic, and relativistic regimes, respectively. The fitted power-law indices are $b=0.75$, $-0.11$, and $-0.80$ in these three regimes. The approximation reproduces the main trends of the numerical loss function over the energy range relevant for EP transport.}
    \label{fig:LossFunctionDatavsPowerLaw}
\end{figure}

For electrons, the adopted analytic loss function is piecewise, as shown in Fig. \ref{fig:LossFunctionDatavsPowerLaw}. This is expressed as

\begin{equation}
\resizebox{0.98\columnwidth}{!}{%
\mbox{
$\displaystyle
L(E)=L_{0}
\begin{cases}
(E/E_{0,{\rm nr}})^{-b_{\rm nr}}, \quad E<E_{0,{\rm tr}},\\[0.2cm]
(E_{0,{\rm tr}}/E_{0,{\rm nr}})^{-b_{\rm nr}}(E/E_{0,{\rm tr}})^{-b_{\rm tr}}, \quad E_{0,{\rm tr}}\le E<E_{0,{\rm rel}},\\[0.2cm]
(E_{0,{\rm tr}}/E_{0,{\rm nr}})^{-b_{\rm nr}}(E_{0,{\rm rel}}/E_{0,{\rm tr}})^{-b_{\rm tr}}(E/E_{0,{\rm rel}})^{-b_{\rm rel}}, \quad E\ge E_{0,{\rm rel}},
\end{cases}
$
}
}
\end{equation}
with the characteristic energies,
\begin{equation}
E_{0,{\rm nr}}=10^{3}\ {\rm eV},
\quad
E_{0,{\rm tr}}=3.9\times10^{5}\ {\rm eV},
\quad
E_{0,{\rm rel}}=2.2\times10^{8}\ {\rm eV}.
\label{eq:characenergies}
\end{equation}
The power-law indices of the loss function are $b_{\rm nr}=0.75$, $b_{\rm tr}=-0.11$, $b_{\rm rel}=-0.80$ 
and the normalisation of the loss function is $L_{0}=1.07\times10^{-15}\ {\rm eV\,cm^{2}}$.
The particle range \citep{Padovani2009} is
\begin{equation}
R(E)=\int_0^{E}\frac{{\rm d}E'}{L(E')}.
\end{equation}

Rather than performing a full transport calculation, we estimate the ionisation rate analytically by introducing a characteristic local particle energy, $E_{0}$, and the corresponding flux normalisation, $j_{0}=j(E_{0})$. We assume a loss function of the form $L(E)\propto L_{0}E^{-b}$ and an injected particle spectrum $j(E)=j_{0}(E/E_{0})^{-a}$, with $L_{0}=L(E_{0})$. In this framework, the spectral index $a$ depends on the energy regime: $a\simeq2$ in the non-relativistic regime, $a\simeq2.25$ in the trans-relativistic regime, and $a\simeq2.5$ in the relativistic regime. We refer to Paper~I for a detailed discussion of the origin of these EP flux indices. Then, the ionisation rate at column density, $N$, \citep{2019ApJ...879...14S} is written as
\begin{equation}
\zeta_{\rm EP}(N)=
\frac{1+b}{a+2b}\,
I_{\rm f}\,
\frac{j_{0}E_{0}L_{0}}{\epsilon_{\rm ion}}
\left(\frac{N}{R_{0}}\right)^{-\gamma},
\end{equation}
with
\begin{small}
\begin{equation}
\gamma=\frac{a+b-1}{1+b},
\quad
I_{\rm f}=\int_{0}^{\infty}\!\left(1+x^{1+b}\right)^{-(a+b)/(1+b)}\,\mathrm{d}x.
\end{equation}
\end{small}
Here, $R_{0}=R(E_{0})$, $\epsilon_{\rm ion}=37\ {\rm eV}$, $b>-1$ and $a+b>1$, as satisfied by the adopted indices. $I_{\rm f}$ is evaluated numerically. The normalization is anchored in the non-relativistic branch, for which $R_{0,{\rm nr}}=E_{0,{\rm nr}}/[(1+b_{\rm nr})L(E_{0,{\rm nr}})]=R(E_{0,{\rm nr}})$. The higher-energy branches are normalized by continuity, as described below. In practice, the electron ionisation rate is evaluated separately in three energy regimes using the characteristic energies Eq.\eqref{eq:characenergies} and the corresponding spectral parameters
\begin{align}
&(a,b)_{\rm nr}=(2.0,\,0.75) \quad \text{for} \quad R(E_{0,{\rm nr}})<N<R(E_{0,{\rm tr}}),\\
&(a,b)_{\rm tr}=(2.25,\,-0.11)\quad \text{for} \quad R(E_{0,{\rm tr}})<N<R(E_{0,{\rm rel}}),\\
&(a,b)_{\rm rel}=(2.5,\,-0.80)\quad \text{for} \quad N>R(E_{0,{\rm rel}}).
\end{align}
The three regimes are joined to form a single ionisation profile for each acceleration layer. At each transition column $N_{\rm t}$, the next branch is written as $\zeta_{\rm next}(N)=\zeta_{\rm previous}(N_{\rm t})(N/N_{\rm t})^{-\gamma_{\rm next}}$, with $N_{\rm t}=R(E_{0,{\rm tr}})$ or $R(E_{0,{\rm rel}})$. Its individual amplitude and normalization column therefore get cancelled out in the matching procedure. The final profile is anchored by the non-relativistic normalization and continued using the higher-energy slopes, with transition columns determined by the cumulative range of the piecewise loss function.
For each radius, the local contributions from all acceleration layers are averaged vertically over the full acceleration region,
\begin{equation}
\zeta_{\rm EP}^{\rm tot}(R,N)=
\frac{\sum_{k}\zeta_{{\rm EP},k}(R,N)\,\Delta z_{k}}{\sum_{k}\Delta z_{k}},
\end{equation}
where the sum runs over all cells satisfying the acceleration criterion. This yields the approximate 2D map $\zeta_{\rm EP}(R,z)$ of the semi-analytic prescription; the thermo-chemical results in the main text instead use the full Paper~I transport calculation.
We also take into account the contribution of secondary electrons to ionisation. The correction factor, $\Phi$, is calculated following the same procedure described in \citet{Padovani2026}, considering electrons as primary ionising particles. This gives

\begin{equation}
\zeta_{\rm e}^{\rm prim+sec} = (1+\Phi)\ \zeta_{\rm e}^{\rm prim}\,,
\end{equation}

with $\Phi=0.56$.
This formalism retains the Paper~I picture, namely local acceleration by turbulent magnetic reconnection followed by EP propagation into denser layers, but in a form that is sufficiently lightweight to be applied to large disc model grids. 

\begin{figure*}
\begin{subfigure}{0.49\linewidth}
    \centering
    \includegraphics[width=0.9\linewidth]{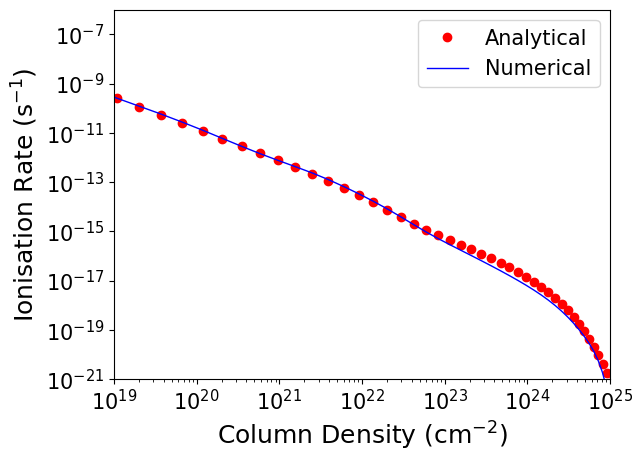}
\end{subfigure}
\begin{subfigure}{0.49\linewidth}
    \centering
    \includegraphics[width=0.9\linewidth]{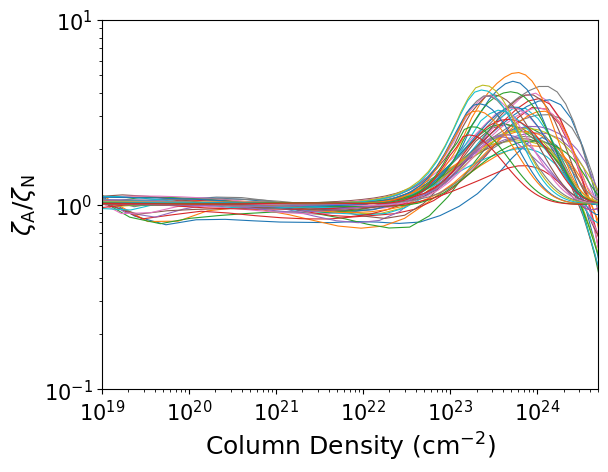}   
\end{subfigure}
\caption{Comparison between the numerical and semi-analytic estimates of the ionisation rate as a function of vertical hydrogen column density. {\it Left}: Ionisation rate profiles at $R=1$ au for the numerical model (solid blue) and the semi-analytic model (red solid-dotted). {\it Right}: Ratio of the semi-analytic ($\zeta_A$) to numerical ($\zeta_N$) ionisation rates for the whole radial range of EP acceleration, showing agreement within a factor of an order of unity over the domain of applicability of the continuous slowing down approximation.}
\label{fig:ComparisonAnalyticNumerical}
\end{figure*}

Figure~\ref{fig:ComparisonAnalyticNumerical} shows that the semi-analytic model reproduces the numerical EP ionisation profile well over almost the full range of considered column densities. The analytic and numerical electron ionisation rates are nearly indistinguishable from $\sim 10^{19}$ to $\sim 5\times10^{22}\,\mathrm{cm^{-2}}$, both in normalization and in slope, and they recover the same progressive steepening of the attenuation towards large column densities. This agreement indicates that the simplified treatment retains the dominant physics of particle energy losses and penetration into the disc.

The right panel of Fig.~\ref{fig:ComparisonAnalyticNumerical} confirms this in the range of applicability of the continuous slowing-down approximation, i.e. $N \lesssim 5\times10^{24}\,\mathrm{cm^{-2}}$ \citep{2018A&A...614A.111P}: over most of the domain, the ratio between the analytic and numerical solutions remains close to unity, typically within $\sim 20$--$30\%$. Over the full extent of the acceleration region (in radii between $\sim 0.1-10$ au), the semi-analytic estimate remains within a factor of $\sim 3$ of the numerical solution. Given the dynamic range involved, two orders of magnitude in radius and more than four in column density, this level of agreement is satisfactory for a reduced model. In addition, for the present application, the method remains fully adequate over the range where EPs dominate over X-rays and where the chemical impact is most relevant.

Because each step is expressed through closed-form prescriptions or simple 1D root finding, the method can be straightforwardly used without the need for a dedicated particle transport solver.
The implementation is available through the GitHub repository provided in the Data availability section.

\section{Dependence of the chemical response on accretion luminosity and dust settling}
\label{app:chem_variation_EP}

\begin{figure*}
 \centering
 
  \includegraphics[width=0.85\linewidth]{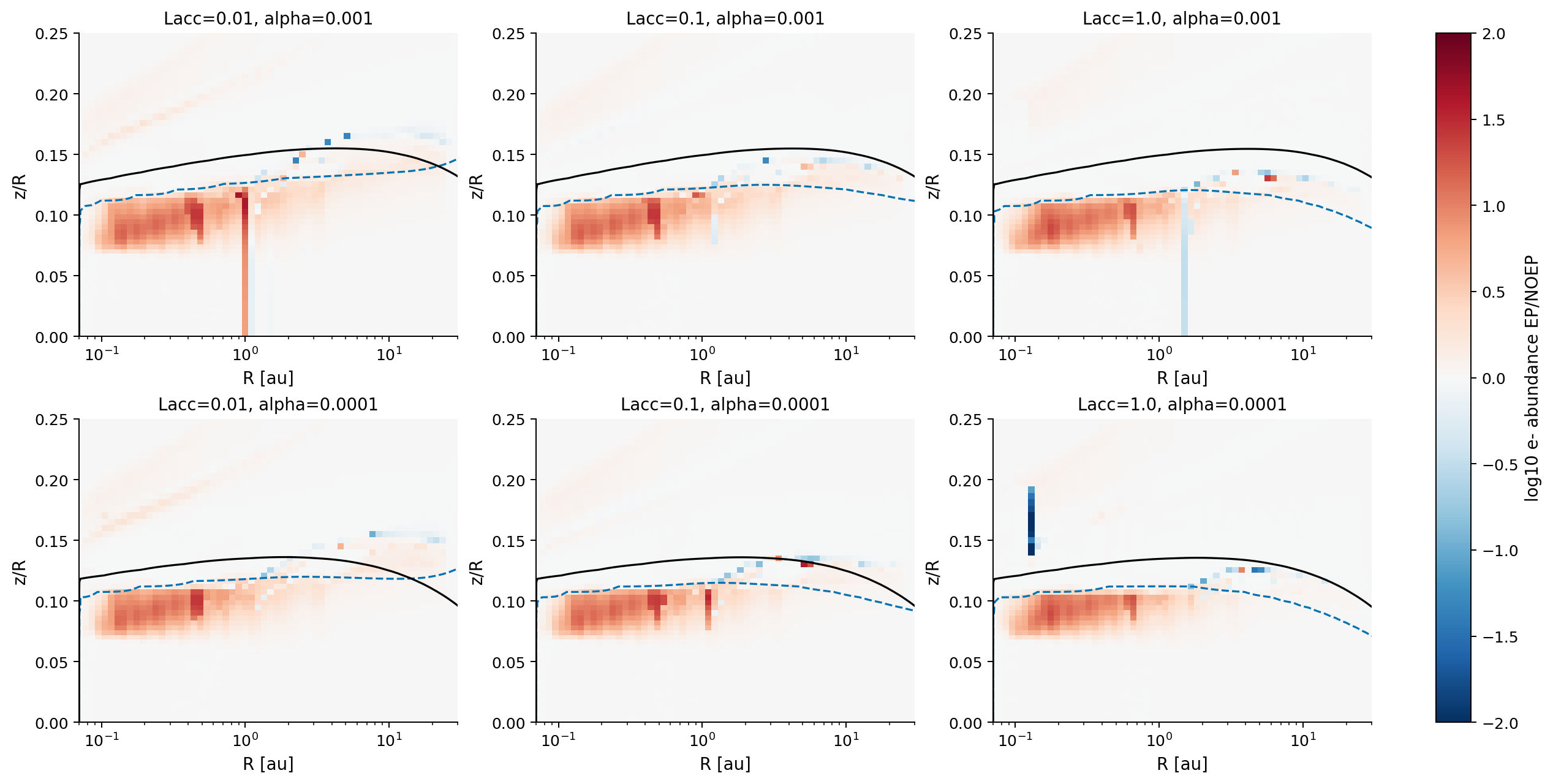}
 \caption{Ratio of the electron abundance, $x_{\rm e}$, in the EP and NOEP models for the grid of accretion luminosities and dust-settling prescriptions. Blue dashed lines and black curves show the reference $\chi=1$ and effective $A_V=1$ surfaces.}
\label{fig:electron_ratio_grid}
\end{figure*}

\begin{figure*}
 \centering
  \includegraphics[width=0.85\linewidth]{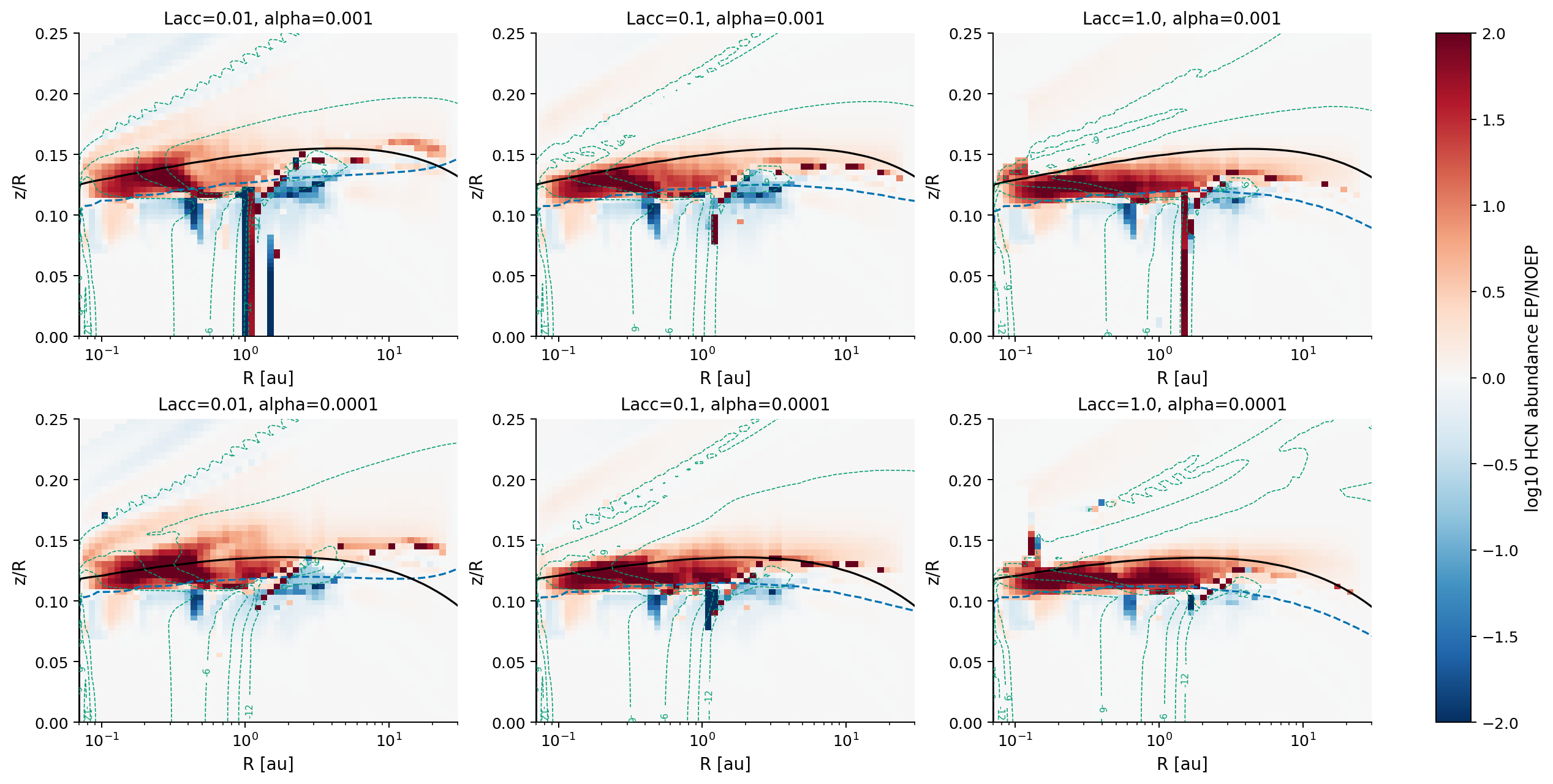}
 \caption{
Same as Fig.~\ref{fig:electron_ratio_grid} but for HCN. Green contours labelled $-12$ , $-9$ and $-6$ give $\log_{10}x_{\rm HCN}$ in the reference model. They distinguish large ratios at negligible abundance from the molecular reservoir.}
\label{fig:HCN_ratio_grid}
\end{figure*}

\begin{figure*}
 \centering
  \includegraphics[width=0.85\linewidth]{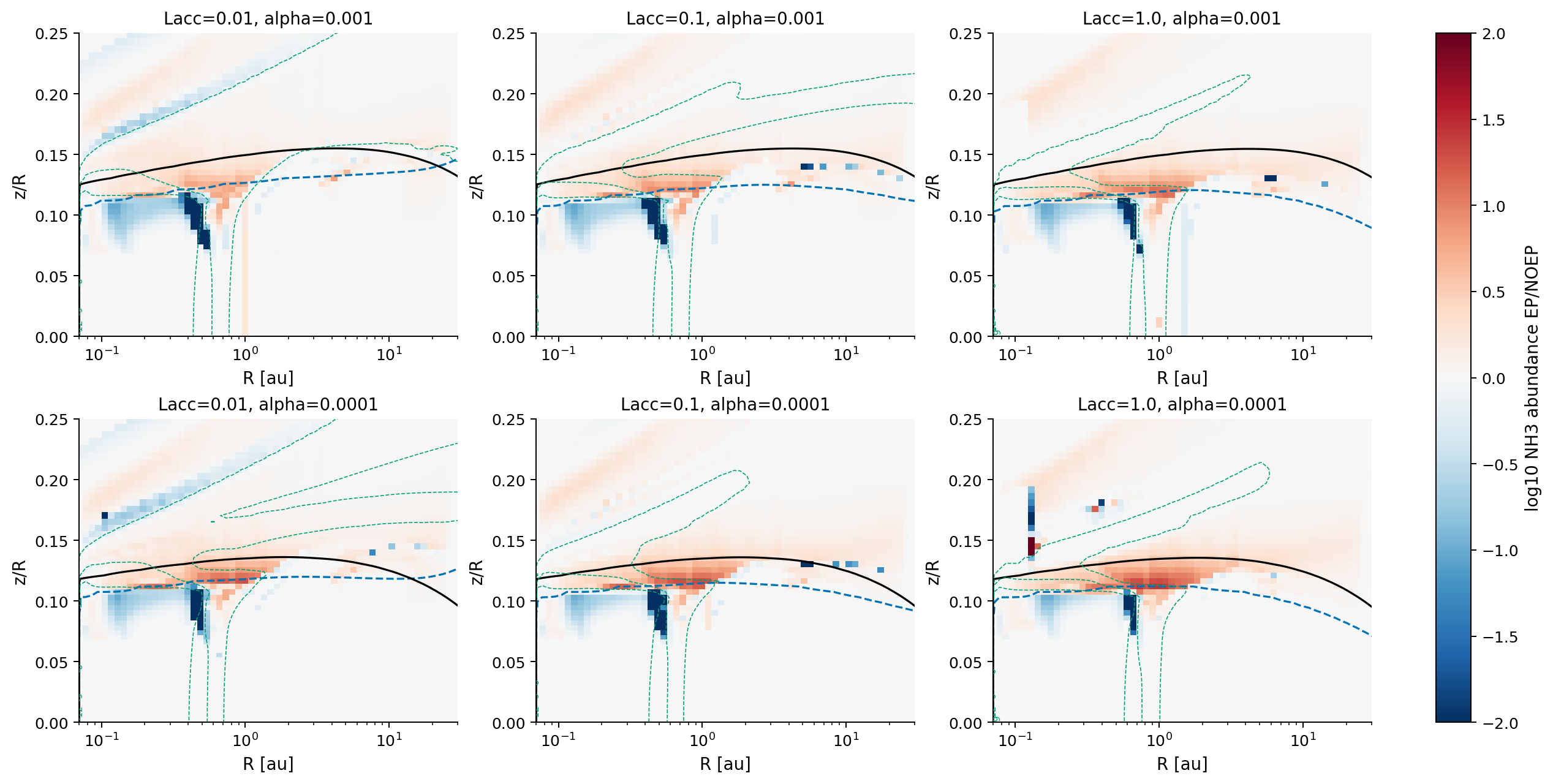}
 \caption{Same as Fig.~\ref{fig:HCN_ratio_grid} but for NH$_3$.}
\label{fig:NH3_ratio_grid}
\end{figure*}

Figures~\ref{fig:electron_ratio_grid}--\ref{fig:NH3_ratio_grid} show the relative abundance variations between the EP and NOEP models across the grid of accretion luminosities and dust-settling prescriptions. The three figures illustrate, respectively, the response of the electron abundance, HCN, and NH$_3$.

Figure~\ref{fig:electron_ratio_grid} shows that the morphology of the electron-abundance response is broadly similar in all models. In each case, the EP-induced enhancement is confined to a relatively deep atmospheric layer, typically centred around $Z/R\sim0.06$--$0.12$. This layer extends from the inner disc to several au, and in some models to several tens of au. Its position follows the shift of the $\chi=1$ boundary, but the overall structure remains similar throughout the grid. This confirms that the increase in $x_e$ is primarily controlled by the depth of EP ionisation deposition in regions where stellar UV photons are already substantially attenuated.

The HCN response, shown in Fig.~\ref{fig:HCN_ratio_grid}, exhibits a more structured dependence on the model parameters. In all cases, HCN is enhanced in a relatively narrow molecular layer located above the main electron-enhanced region, typically around $Z/R\sim0.11$--$0.15$. The enhancement is most extended in the low-$L_{\rm acc}$ models, where the HCN$^{\rm EP}$/HCN$^{\rm NOEP}$ ratio remains above unity over a broad radial interval reaching roughly $\sim10$--$20$ au. In the higher-$L_{\rm acc}$ cases, the enhanced layer is still visible but becomes narrower and less vertically extended. In addition, a region of HCN depletion is visible at lower altitudes, below the $\chi=1$ transition. This deeper depletion is more pronounced in the low-luminosity models and in the models with stronger vertical mixing.

Figure~\ref{fig:NH3_ratio_grid} shows that NH$_3$ behaves in the opposite sense. In most models, NH$_3$ is depleted in a layer located around $Z/R\sim0.08$--$0.12$ in the inner few au, that is, somewhat deeper than the HCN-enhanced layer. The depletion is strongest in the low-$L_{\rm acc}$ cases, where the NH$_3^{\rm EP}$/NH$_3^{\rm NOEP}$ ratio falls well below unity over a broad radial range. As the accretion luminosity increases, this depleted region becomes less pronounced and more spatially confined. The comparison between settling prescriptions shows a similar tendency: stronger vertical mixing produces a broader molecular response, whereas more settled discs exhibit a more compact pattern.

The grid therefore reveals a consistent picture. The electron abundance responds in a comparatively robust way across the parameter space, because it is mainly tied to the depth of EP ionisation in shielded gas. By contrast, HCN and NH$_3$ are more sensitive to the detailed disc structure because they respond in the intermediate layers where UV attenuation, dust shielding, and ion-molecule chemistry jointly determine the sign and amplitude of the EP effect. Lower accretion luminosity and stronger vertical mixing both favour a broader EP-sensitive molecular region, leading to a more extended HCN enhancement and a stronger NH$_3$ depletion.


 \section{HCN–EP network}
\label{app:hcn_ep_network}
To clarify the chemical origin of the HCN enhancement, we analysed the local HCN formation network at $R=0.40,\mathrm{au}$ and $Z/R=0.14$.
This position illustrates a local chemical response, but does not represent the region dominating the selected HCN band. The direct line contributions discussed in Sect.~\ref{sec:impactobservables} are required to connect the chemistry to the emergent spectrum.
At this location, the EP ionisation rate is higher than the combined CR and X-ray ionisation rate in the NOEP model by a factor of $\sim 2.5$, while the electron abundance remains nearly unchanged. Therefore, the HCN enhancement is not caused by a large increase in the electron fraction, but by changes in the neutral and ion–molecule reaction network.

We constructed a reduced chemical network by recursively following the local HCN formation budget. Starting from the main HCN-producing reactions, we identified the chemically relevant precursor species and then analysed their own dominant formation routes. Abundant background reactants such as $\mathrm{H}$, $\mathrm{H_2}$, $\mathrm{e^-}$, photons, and dust grains were not followed further. The recursion was stopped when an EP-linked reaction was reached, when a species had already been visited, or when the maximum recursion depth was reached. At each step, the corresponding reaction rates were extracted at the same grid point in the EP and NOEP models. This procedure allows us to separate reactions that dominate the local formation budget from reactions that are specifically enhanced by EP ionisation.

At the selected location, the dominant HCN formation pathway is
\begin{equation}
\mathrm{H_2 + CN \rightarrow HCN + H}.
\end{equation}
This reaction accounts for about $84\%$ of the total HCN formation rate in the EP model, compared with about $57\%$ in the NOEP model. The greater contribution of this channel is driven by the increase in the CN abundance. The CN reservoir is in turn connected to the enhanced production of atomic carbon through CR-induced photodissociation (CRPHOT) of CO. The main causal sequence can therefore be written as
\begin{equation}
\mathrm{CO}
\xrightarrow{\rm CRPHOT}
\mathrm{C}
\rightarrow
\mathrm{CN}
\rightarrow
\mathrm{HCN}.
\end{equation}
In this pathway, EPs amplify the production of atomic carbon, which feeds CN and subsequently strengthens the main neutral route to HCN.

Secondary neutral channels also contribute to the HCN increase. In particular,
$\mathrm{N + HCO \rightarrow HCN + O}$
and
$\mathrm{N + CH_2 \rightarrow HCN + H}$
are both enhanced in the EP model. These branches are linked to the same upstream EP-sensitive chemistry, because CR-induced photodissociation increases the availability of atomic C and N, while carbon-bearing reactions feed the HCO and CH$_2$ reservoirs. Although these reactions remain secondary compared with the CN route, they reinforce the net increase in HCN formation.

Gas–grain chemistry plays a more limited role at this location. The desorption-related channel
$\mathrm{HCN\# + dust \rightarrow HCN + dust}$
contributes only about $11\%$ of the HCN formation rate in both models, and its rate is not significantly modified by the presence of EPs. Similarly, the ion–molecule route,
\begin{equation}
\mathrm{HCNH^+ + e^- \rightarrow HCN + H},
\end{equation}
is connected to the EP-driven ionisation chain initiated by the direct ionisation of $\mathrm{H_2}$, but its local contribution to the HCN formation budget remains below $1\%$. This reaction therefore acts mainly as a minor recycling channel rather than as the controlling source of HCN.
At this location, the EP response primarily increases neutral HCN precursors; HCNH$^+$ recombination and gas--grain exchange remain secondary.

\section{Origin and structure of the HCN emission}
\label{app:OriginStructureHCNEmission}
\begin{figure*}[h!]
\centering
\includegraphics[width=\linewidth]{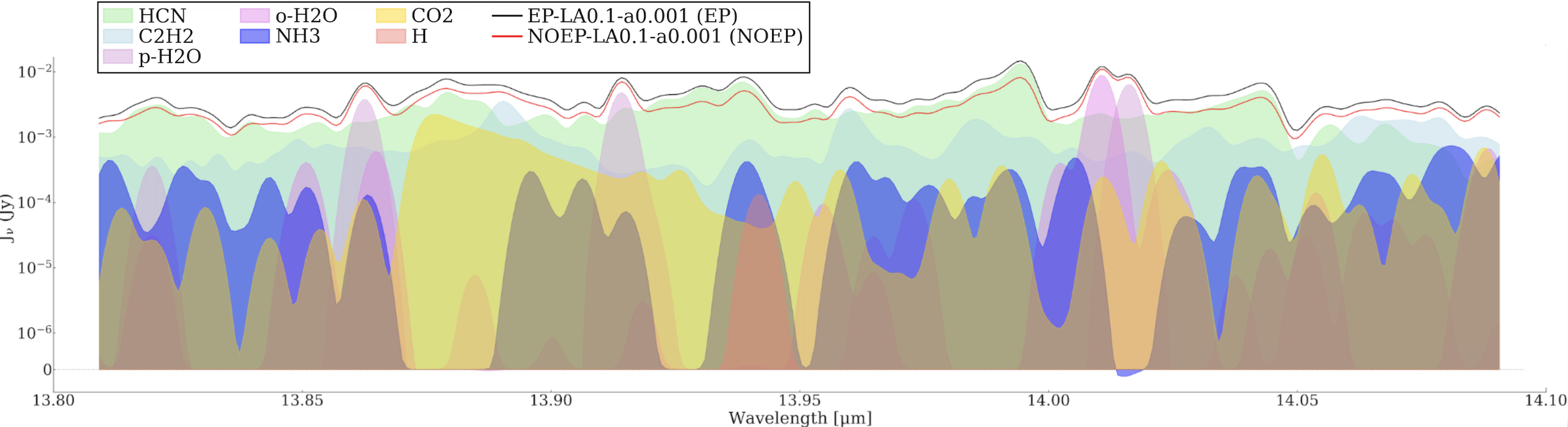}
\caption{Continuum-subtracted spectral zoom of HCN, C$_2$H$_2$, CO$_2$, p-H$_2$O, o-H$_2$O, NH$_3$ and H at resolving power 3000.}
\label{fig:spectral_decomposition}
\end{figure*}

To illustrate the origin of the spectral features in the wavelength range used to characterise the HCN emission, Fig.\ref{fig:spectral_decomposition} shows the continuum-subtracted spectrum between 13.8 and 14.1$\mu$m for the fiducial model. The spectra obtained with and without EP ionisation are compared, together with the contributions from the individual molecular species included in the line estimate. This decomposition allows us to assess the degree of line blending in this region and to identify which species contribute to the spectral variations attributed to HCN. A logarithmic representation is used to make the weaker spectral components visible alongside the strongest molecular features.

\begin{figure*}
\centering
\includegraphics[width=0.85\textwidth]{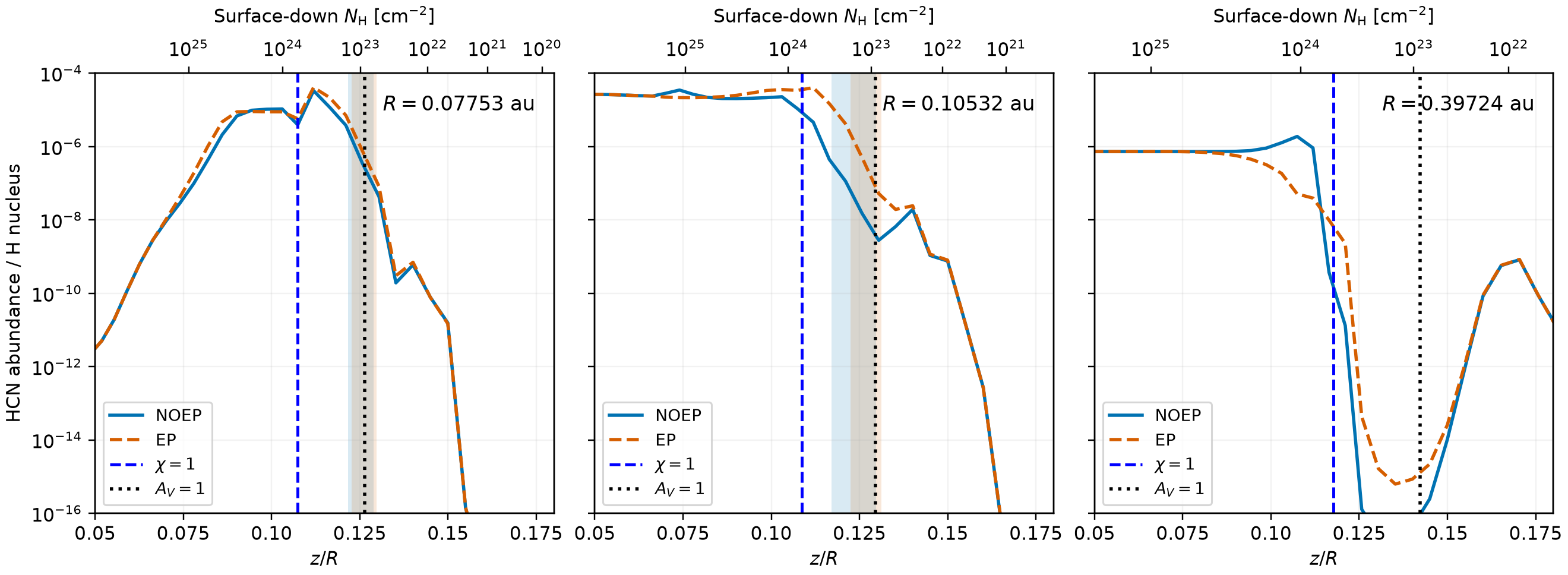}
\caption{Vertical HCN abundance profiles in the NOEP (solid blue) and EP (dashed orange) models at three radii. The lower axes show $Z/R$, and the upper axes indicate the hydrogen column density integrated from the disc surface. Shaded regions mark the 5--95\% vertical contribution intervals of the integrated HCN emission between 10 and 25~$\mu$m, calculated separately for each model. Shading is shown only where the selected radius lies within the corresponding radial 5--95\% emission interval; neither model satisfies this condition at $R=0.40$~au. The vertical dashed blue and dotted black lines indicate $\chi=1$ and $A_V=1$, respectively, in the reference model.}
\label{fig:hcn_surface_column}
\end{figure*}

Figure~\ref{fig:hcn_surface_column} compares the vertical HCN abundance profiles in the fiducial models with and without EPs at three radii. The lower axes show $Z/R$, while the upper axes give the hydrogen-nucleus column density integrated from the disc surface. The reference $\chi=1$ and $A_V=1$ surfaces provide landmarks for the local irradiation and shielding conditions. The shaded intervals delimit the 5--95\% cumulative vertical contribution to the HCN emission integrated between 10 and 25~$\mu$m, evaluated separately for each model. At each radius, these contributions are accumulated from the disc surface towards the midplane. Shading is displayed only when the radius also lies within the corresponding 5--95\% cumulative radial emission interval.
At $R=0.078$ and $0.105$~au, the shaded intervals locate the emitting layers relative to the steep vertical abundance gradients. The EP and NOEP models exhibit differences in both the HCN abundance and the vertical distribution of the emergent emission. These contribution intervals account for excitation and radiative transfer as well as the molecular abundance; consequently, the abundance maximum alone does not identify the material dominating the observed band. Similarly, the reference $A_V=1$ surface is a shielding indicator rather than a measure of the optical depth of the HCN lines or the dust continuum at their wavelengths.
At $R=0.40$~au, neither model lies within its radial 5--95\% emission interval and, thus, no emitting-layer shading is shown. This does not imply that the local emission vanishes, but indicates that this radius lies outside the central radial interval contributing most of the band flux. Therefore, the large relative HCN enhancement in the low-abundance layer at this radius should not be interpreted as representative of the gas producing the integrated HCN emission. Together, these profiles demonstrate why the chemical response must be interpreted alongside the radial and vertical emission contributions.

\begin{figure*}
\centering
\includegraphics[width=0.8\linewidth]{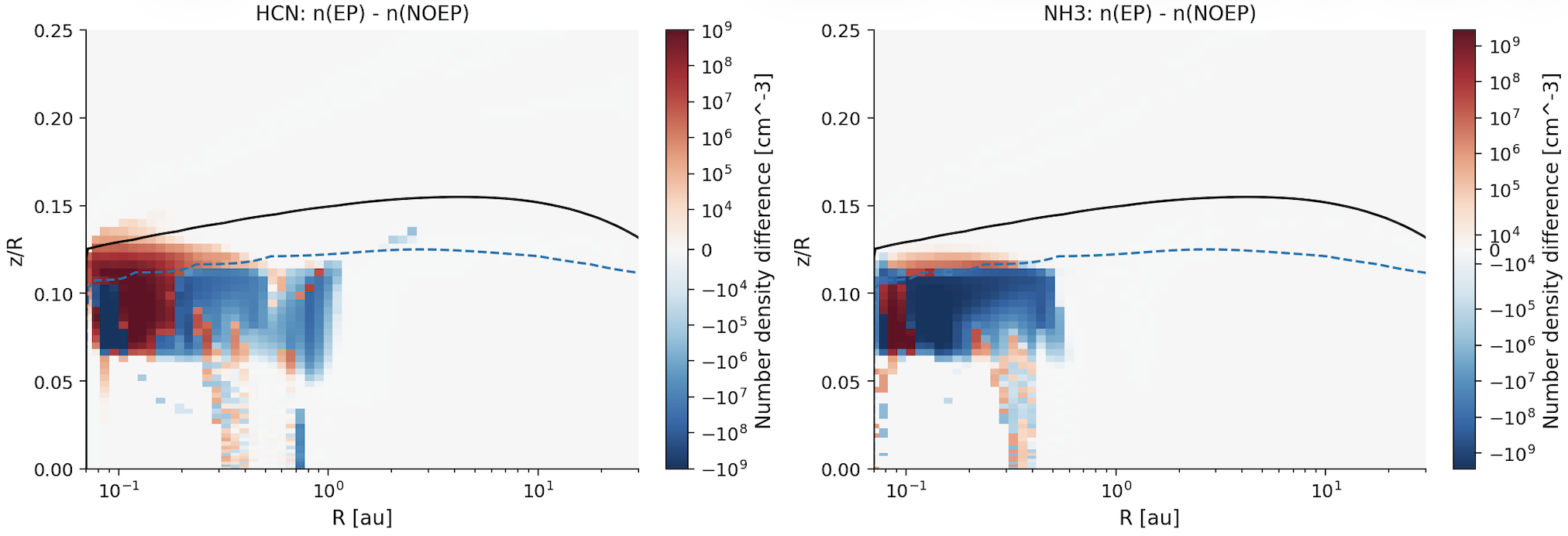}
\caption{Absolute molecular-density changes for HCN (\textit{left}) and NH$_3$ (\textit{right}) in the fiducial models. Number-density difference $n_{\rm EP}-n_{\rm NOEP}$, with red and blue indicating enhancement and depletion, respectively. Black solid and blue dashed curves mark the reference $A_V=1$ and $\chi=1$ surfaces, respectively.}
\label{fig:absolute_material}
\end{figure*}
Figure~\ref{fig:absolute_material} complements the abundance-ratio maps by showing the absolute number-density differences, $\Delta n=n_{\rm EP}-n_{\rm NOEP}$ of HCN and NH$_3$. The largest absolute changes occur in the inner disc, predominantly below the reference $\chi=1$ surface. Enhancements and depletions coexist at different radii and heights, while the vertically integrated columns remain similar over much of the disc. These diagnostics distinguish changes involving substantial molecular densities from large relative enhancements in regions where the reference abundance is very small.
\begin{figure}
\centering
\includegraphics[width=0.8\linewidth]{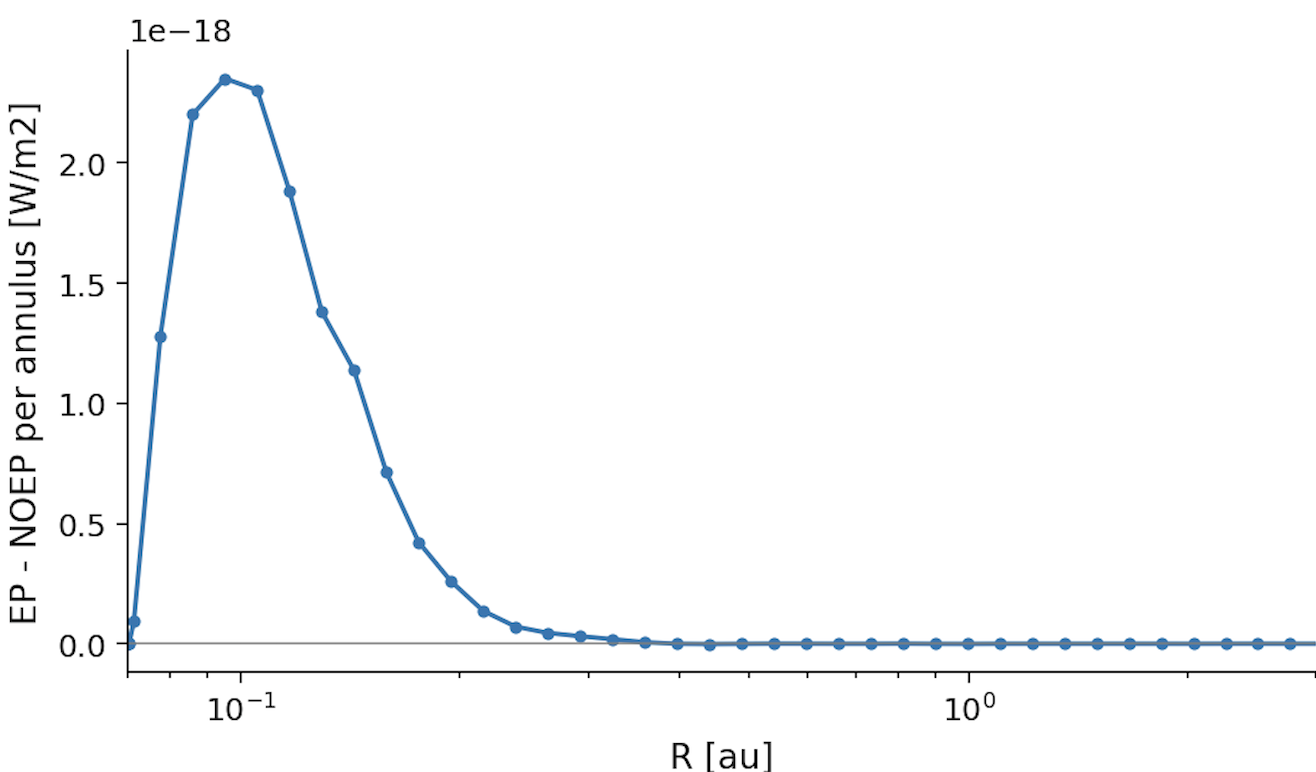}
\caption{Radial distribution of the HCN emission excess in the fiducial EP model. Each point gives the signed flux difference, $F_{\rm EP}-F_{\rm NOEP}$, contributed by one model annulus, summed over the common selection of HCN transitions described in the text. The values are integrated contributions per annulus, rather than flux densities per unit radius. The excess is dominated by the innermost disc, near $R\simeq0.1$~au. The horizontal grey line marks zero.}
\label{fig:band_origin}
\end{figure}
Figure~\ref{fig:band_origin} connects this chemical response to the emergent emission by showing the radial distribution of the HCN flux difference between the EP and NOEP models. The excess is concentrated near $R\simeq0.1$~au and decreases rapidly outwards, with little contribution from radii beyond a few tenths of an au. Consequently, the chemical structure near $R=0.4$~au does not represent the region responsible for most of the HCN emission excess.

Together, these figures show that the EP-induced spectral response need not involve a comparable increase in the total molecular reservoir. The vertical columns include deeper material whose contribution to the emergent radiation is limited by excitation and opacity, whereas the line flux responds to changes within the emitting layers. The radial flux contributions therefore provide the direct connection between the local chemical response and the integrated spectral enhancement.

\end{document}